\documentclass{article}
\usepackage{arxiv}
\usepackage{cite}
\usepackage{amsmath,amssymb,amsfonts}
\usepackage{algorithm}
\usepackage{algpseudocode}
\usepackage{array}
\usepackage{graphicx}
\usepackage{textcomp}
\usepackage{bmpsize}
\usepackage{stfloats}
\usepackage{verbatim}
\usepackage{xcolor}
\usepackage{makecell}
\usepackage{caption}
\usepackage{tabularx}
\usepackage{enumitem}
\usepackage[colorlinks=true,urlcolor=black]{hyperref}
\def\BibTeX{{\rm B\kern-.05em{\sc i\kern-.025em b}\kern-.08em
    T\kern-.1667em\lower.7ex\hbox{E}\kern-.125emX}}
\newcommand{\ok}[1]{\textcolor{green!45!black}{#1}}    
\newcommand{\bad}[1]{\textcolor{red!75!black}{#1}}     
\newcommand{\rsec}[1]{\par\smallskip\textbf{#1}\par}   

\title{The Binary Speaks: Fine-Tuning a Vision-Language Model to Identify and Describe Malware from its Bytes.}

\author{
\textbf{Saraga Sakthidharan}\textsuperscript{1*}, \textbf{Naveen P J}\textsuperscript{2}, \textbf{Nandakrishna Giri}\textsuperscript{1},
\textbf{Vinod P.}\textsuperscript{2}, \textbf{Antonino Nocera}\textsuperscript{1}\\
\\
\textsuperscript{1}Department of Electrical, Computer and Biomedical Engineering, University of Pavia, Pavia, Italy \\
\textsuperscript{2}Department of Computer Applications, Cochin University of Science and Technology, Kerala, India \\
\textsuperscript{*}Corresponding author
}

\begin{document}
\maketitle

\begin{abstract}
Malware volumes demand analysis tools that scale beyond manual triage. We present an agentic pipeline in which two LLM agents analyse VirusTotal and FLARE CAPA data and a gemini-3.1-flash-lite based judge agent merges their outputs into a forensic report. The resulting 4000 reports over ten malware families, each paired with a grayscale byte image, are used to fine-tune OpenFlamingo-3B with LoRA to identify the family of a sample and describe its behaviour from the image alone. On 800 held-out samples, the model identifies the family in $91.3 \pm 0.6\%$ of cases, is well calibrated (ECE 0.019) and writes a report for each sample, whereas current VLMs without fine-tuning are at chance level. Image-ablation and occlusion analyses show that its outputs are grounded in the image, mostly in PE headers, read-only data and resources. Image-only CNNs classify slightly better (93.0\%) but provide no report, and template and retrieval baselines score higher on text metrics because they copy stored expert reports of other files; these conclusions hold on test samples without near-duplicates in the training data. Appending random bytes amounting to 1\% of the file size reduces the VLM's accuracy by 11 points, revealing where it needs robustness before deployment.
\end{abstract}


\section{Introduction}
Security vendors receive hundreds of thousands of new malware samples every day and only a small fraction of them can be examined by an analyst. Triage therefore has two questions to answer quickly for each sample, \emph{what is it}, i.e.\ to which known family does it belong, and \emph{what does it do}, i.e.\ which capabilities and ATT\&CK techniques should the analyst expect. Although traditional signature matching and dynamic sandboxing answer these questions reliably, their slow execution speeds and high per-sample operational costs have driven the shift toward static, machine-learning-based alternatives.

In this context, a promising research direction consists in rendering the bytes of an executable as a grayscale image and using the power of vision deep learning models to classify the image~\cite{nataraj2011malware}. Image-based classifiers accurately identify malware families without disassembly or execution~\cite{vasan2020imcfn,o2022image,nie2026pyramal}, but they answer only the first question. Their output is a label, and the explanation methods for them point to regions of the image~\cite{ullah2022explainable}, not to behaviors on which an analyst could act. The second question is answered by textual threat intelligence, VirusTotal reports, AVClass labels~\cite{Sebastin2016AVclassAT} and static capability detection with FLARE CAPA describe a sample in terms of verdicts, imports and ATT\&CK techniques. However, this information is scattered over several sources, and condensing it into a report is typically a manual work.

Vision-language models (VLMs) can, in principle, answer both questions with a single model, given the byte image, they can name the family and describe the sample in natural language. Two obstacles stand in the way. First, there is no dataset that pairs byte images with forensic reports, and writing such reports by hand does not scale; large language models (LLMs) can draft them from threat intelligence, but a single LLM is prone to omissions and hallucinations~\cite{ullah2024llms}. Second, it is unclear what such a model actually learns, a report can look plausible while copying the format of its training data, and the text-similarity metrics usually used to evaluate generated text cannot tell the two apart. Recent work fine-tunes a VLM on byte images for classification with short rationales~\cite{xu2026vimar}; full forensic reports, and an evaluation that separates description from format, have not been addressed.

We tackle these challenges through an agentic pipeline that combines VirusTotal and FLARE CAPA data to generate forensic malware reports. Two LLM agents, based on different models (\texttt{qwen3-32b} and \texttt{llama-4-scout-17b-16e-instruct}), independently analyse each sample, while a judge agent (\texttt{Gemini 3.1 Flash Lite}) evaluates and consolidates their findings into a single report. We pair 4,000 resulting reports, spanning ten malware families, with corresponding grayscale byte images and validate the reports through expert assessment. The resulting dataset is used to fine-tune OpenFlamingo-3B with LoRA. We evaluate the model on family identification, forensic report generation, visual grounding, generalisation to samples without near-duplicates in the training set, and robustness to byte-level perturbations.

The fine-tuned model achieves a family identification accuracy of $91.3 \pm 0.6\%$ on held-out samples, with an expected calibration error of 0.019. Although image-only CNNs achieve slightly higher classification accuracy, they cannot generate forensic reports. The VLM generates reports directly from byte images, but its outputs remain limited in sample-specific detail and are vulnerable to certain byte-level perturbations. Our evaluation also identifies limitations in conventional text-similarity metrics and in the use of retrieved examples during inference.

We evaluate the framework through the following research questions:
\begin{itemize}
    \item \textbf{RQ1:} Can a multi-agent LLM pipeline with judge-based arbitration transform raw threat intelligence into reliable forensic annotations at scale?
    \item \textbf{RQ2:} Can parameter-efficient fine-tuning a VLM on paired binary byte-plot images and synthesized forensic reports enable a VLM to jointly classify malware families and generate grounded behavioral descriptions directly from static visual representations? To what extent are those outputs grounded in structural visual features rather than linguistic priors?
    \item \textbf{RQ3:} How does the fine-tuned VLM compare with task-specific baselines (image classifiers, template and retrieval systems), and how faithful and robust are its outputs?
\end{itemize}
Based on these research questions, our work makes the following contributions:
\begin{itemize}
    \item\textbf{Multi-agent forensic labelling pipeline and dataset:} We develop an automated pipeline in which two LLM agents independently analyse VirusTotal and CAPA data, while a judge agent consolidates their findings into forensic reports. We use this pipeline to construct a dataset of 4,000 byte-image/report pairs spanning ten malware families and validate the judge-arbitrated reports through expert assessment.
    \item\textbf{A unified VLM for malware family identification and forensic report generation:} We fine-tune OpenFlamingo-3B with LoRA to perform both malware family identification and forensic report generation. The model achieves an accuracy of $91.3 \pm 0.6\%$ on held-out samples across three random seeds, produces well-calibrated confidence estimates, and generates forensic reports that follow the structure of expert annotations without accessing a report database during inference. In contrast, current VLMs without fine-tuning exhibit near-random classification accuracy on the same task. Image-ablation controls, feature-space measurements, and PE-section-based occlusion analysis provide evidence that the model grounds its predictions and generated reports in the input byte images.
    \item\textbf{A baseline-driven evaluation of VLM forensic reporting:} we compare the VLM with image-only classifiers, with current VLMs used without fine-tuning, and with template and retrieval baselines that return stored training reports; we repeat the evaluation on test samples without near-duplicates in the training data, show that standard lexical and embedding metrics are largely insensitive to the image, quantify fabricated identifiers in the generated reports, and test two combinations of the VLM with retrieval.
    \item\textbf{Robustness analysis:} we measure the effect of byte-level perturbations, including appended data, header edits and changes of the image folding width, on the VLM and on the baselines.
\end{itemize}
The rest of the paper is structured as follows. Section~\ref{sec:related} covers related work on visual malware detection and automated threat labelling. Section~\ref{sec:method} describes the pipeline, the dataset and the VLM fine-tuning. Section~\ref{sec:eval} presents the evaluation protocol and the baselines, and Section~\ref{sec:results} reports the results. Section~\ref{sec:disc} discusses the findings and limitations, and Section~\ref{sec:concl} concludes the paper.

\section{Related Work}\label{sec:related}

\textbf{Image-based malware classification.} Nataraj et al.~\cite{nataraj2011malware} introduced the rendering of malware binaries as grayscale images, with a folding width that depends on the file size, and showed that texture features separate malware families; the Malimg dataset of that work is still a standard benchmark. Later work replaced hand-crafted features with convolutional networks: Vasan et al.~\cite{vasan2020imcfn} fine-tuned ImageNet-pre-trained CNNs on colour-mapped byte images, and O'Shaughnessy and Sheridan~\cite{o2022image} studied space-filling curves that preserve the locality of the byte sequence better than row-wise folding. Nie and Zhu~\cite{nie2026pyramal} classify raw byte images with a pyramid network without extracting PE headers. Networks that read the raw byte sequence directly are an alternative to images~\cite{raff2018malconv}. 
These models produce accurate labels but no description of what the sample does. Byte-level models are also known to be sensitive to small, functionality-preserving changes of the file, such as appended bytes or modified headers~\cite{kolosnjaji2018adversarial,suciu2019exploring,demetrio2021functionality}, a weakness we revisit for the VLM.

\textbf{Explaining malware classifiers.} Explanations for image-based classifiers typically highlight the regions of the image that drive the decision. Ullah et al.~\cite{ullah2022explainable} combine transfer learning in several visual representations with such explanations; the result tells an analyst \emph{where} the evidence lies in the file, but not \emph{what} the sample does. We conduct a parallel occlusion analysis mapped directly to Portable Executable (PE) sections to verify whether the vision-language model (VLM) grounds its predictions in structural image features, and we pair these attribution results with a generated behavioral description.

\textbf{LLMs for threat intelligence and labelling.} LLMs are increasingly used to process unstructured security data; Ferrag et al.~\cite{ferrag2025generative} review their applications and weaknesses in cybersecurity. Their reliability is limited: Ullah et al.~\cite{ullah2024llms} show that LLMs cannot reliably identify and reason about security vulnerabilities, with inconsistent and partly hallucinated answers. Labelling malware from the verdicts of many antivirus engines is a related problem, which AVClass~\cite{Sebastin2016AVclassAT} solves by normalising and voting over vendor labels; we use its family labels as input. Instead of relying on a single LLM, our pipeline lets two LLMs based on different models analyse the same data and a judge agent reconcile their reports against the source, and we validate the result with domain experts.

\textbf{Vision-language models.} Flamingo~\cite{alayrac2022flamingo} connects a frozen vision encoder to a frozen language model through gated cross-attention and is pre-trained on interleaved image--text data; OpenFlamingo~\cite{awadalla2023openflamingoopensourceframeworktraining} is its open reproduction, and instruction-tuned models such as LLaVA~\cite{liu2023llava}, Qwen2.5-VL~\cite{bai2025qwen25vl} and SmolVLM~\cite{marafioti2025smolvlm} follow chat-style prompts. 
These models are trained on natural images and do not transfer to byte images without adaptation. Closest to our work, Xu~\cite{xu2026vimar} fine-tuned SmolVLM with supervised fine-tuning and reinforcement learning (GRPO) on $64 \times 64$ Malimg byteplots for family classification, similarity judgement and zero- and few-shot classification of held-out families, with short rationales distilled from GPT-4o as supervision; the same work shows that SmolVLM and GPT-4o without domain training are far below a CNN (13.2\% and 20.2\% accuracy on 21 families). Its output is a label with a brief justification. We instead generate full forensic reports grounded in multi-agent analyses of threat intelligence, and evaluate them as reports.

\textbf{Evaluation of learned malware analysis.} Arp et al.~\cite{arp2022dos} and Pendlebury et al.~\cite{pendlebury2019tesseract} show that common evaluation practices, such as random splits that place related variants in both training and test data, inflate the performance of learning-based malware analysis. 
For generated text, overlap metrics such as BLEU and ROUGE and embedding metrics such as BERTScore~\cite{zhang2020bertscoreevaluatingtextgeneration} reward wording rather than content. We therefore report results on test samples without near-duplicates, compare generated reports with template and retrieval baselines that return stored expert reports, measure how much the metrics depend on the image, and complement them with a manual assessment.

\textbf{Positioning.} Table~\ref{tab:comparison} summarises the distinction between prior work and our approach. Unlike previous image-based malware classifiers and VLMs that produce labels or short rationales, our approach combines multi-agent forensic report generation with a fine-tuned VLM that jointly identifies malware families and generates forensic reports from byte images. We additionally evaluate report quality, visual grounding and robustness.

\begin{table*}[t!]
\caption{Comparison with related approaches}
\label{tab:comparison}
\centering
\resizebox{\textwidth}{!}{%
\begin{tabular}{lcllll}
\hline\noalign{\smallskip}
\textbf{Ref.} & \textbf{Year} & \textbf{Input} & \textbf{Model} & \textbf{Output} & \textbf{Label source} \\
\noalign{\smallskip}\hline\noalign{\smallskip}
Nataraj et al.~\cite{nataraj2011malware}        & 2011 & Byte image          & Texture features + k-NN & Family label                 & AV labels \\
Vasan et al.~\cite{vasan2020imcfn}              & 2020 & Byte image          & CNN                     & Family label                 & Dataset labels \\
O'Shaughnessy \& Sheridan~\cite{o2022image}     & 2022 & Byte image          & CNN                     & Family label                 & Dataset labels \\
Ullah et al.~\cite{ullah2022explainable}        & 2022 & Byte images         & Transfer learning       & Label + relevance map        & Dataset labels \\
Nie \& Zhu~\cite{nie2026pyramal}                & 2026 & Byte image          & Pyramid network         & Family label                 & Dataset labels \\
Ullah et al.~\cite{ullah2024llms}               & 2024 & Source code         & LLM                     & Vulnerability judgement      & -- \\
Xu~\cite{xu2026vimar}                           & 2026 & Byte image          & Fine-tuned VLM          & Label + short rationale      & Dataset labels, GPT-4o rationales \\
\textbf{Ours}                                   & \textbf{2026} & \textbf{Byte image} & \textbf{Fine-tuned VLM} & \textbf{Family + forensic report} & \textbf{Multi-agent pipeline, expert-validated} \\
\noalign{\smallskip}\hline
\end{tabular}%
}
\end{table*}

\section{System Architecture and Methodology}\label{sec:method}
The following section describes the approaches used to acquire and create the dataset, as well as the methodology applied in this investigation.

\subsection{Data acquisition and Dataset creation}\label{sec:dataset}
The malware samples used in our research have been sourced from VirusShare\cite{virusshare} - a large public malware repository. 
Our study therefore focuses on ten malware families, each represented by at least 400 samples in our collection, namely: zbot, winwebsec, renos, smartfortress, tdss, zeroaccess, vundo, onlinegames, fakerean, and cycbot.
 Table~\ref{tab:widths} also lists how the 4000 samples are distributed over the file-size ranges.\\
Our dataset consists of paired image and text samples, where each image is the visual representation of malware, accompanied by its detailed textual description. The textual descriptions are generated automatically by the multi-agent pipeline described below; the quality of the generated descriptions was then manually validated by two human experts as described in Section~\ref{sec:QA}.
\subsubsection{Image Creation Pipeline}\label{sec:imagegen}
To prepare the target samples for visual analysis, we developed a preprocessing pipeline, that translates raw binary files into two-dimensional greyscale images. The script reads the target file strictly as a raw binary stream. This bypasses any internal structural parsing (such as PE headers) and extracts the continuous sequence of bytes as a one-dimensional array of 8-bit unsigned integers. In this format, every individual byte inherently maps to a pixel intensity value ranging from 0 (pure black) to 255 (pure white).

A critical step in our methodology is preserving the local byte relationships of the binary before standardisation. Instead of immediately forcing the 1D array into a fixed square, following Nataraj et al.~\cite{nataraj2011malware}, we fold it at a width that depends on the file size, with a single width of 512 for 200--1000~KB (Table~\ref{tab:widths}; 1~KB = 1024 bytes). Small files are folded into narrow images and large files into wide ones, so that the intermediate image has a moderate aspect ratio before resizing.

\begin{table}[!t]
\caption{Folding width as a function of file size}
\label{tab:widths}
\centering
\resizebox{.39\textwidth}{!}{%
\begin{tabular}{lcc}
\hline
\textbf{File size} & \textbf{Width (pixels)} & \textbf{Samples} \\
\hline
$<$ 10 KB        & 32   & 4 \\
10 -- 30 KB      & 64   & 124 \\
30 -- 60 KB      & 128  & 214 \\
60 -- 100 KB     & 256  & 373 \\
100 -- 200 KB    & 384  & 1768 \\
200 -- 1000 KB   & 512  & 1501 \\
$\geq$ 1000 KB   & 1024 & 16 \\
\hline
\end{tabular}%
}
\end{table}

Using this dynamic width, we calculate the required height to accommodate the entire byte sequence. If the total byte count does not form a mathematically perfect rectangle, we pad the tail end of the 1D array with zero-values to complete the final row. The array is then reshaped into a 2D matrix and rendered as an 8-bit greyscale image.

Since the subsequent neural network architecture requires uniform input dimensions, we standardize all dynamically shaped visual representations through a final resizing step. We apply Lanczos resampling~\cite{duchon1979lanczos} to resize each image to a fixed resolution of $128 \times 128$ pixels. Lanczos resampling, a windowed-sinc filter, offers a good compromise between suppressing aliasing and preserving sharp transitions when an image is reduced in size~\cite{turkowski1990filters}, which helps retain the band structure of the byte layout in the smaller image. We then save the standardized images in PNG format. We then save the standardized images in PNG format. Appendix~\ref{app:bintoimg} presents the complete procedure as an algorithm.\\

\begin{figure*}[!t]
\centering
\includegraphics[width=\textwidth]{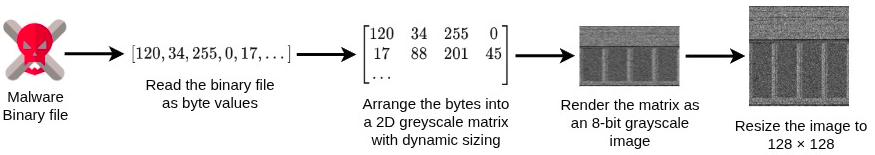}
\caption{Image Generation Pipeline} \label{fig1}
\end{figure*}

\subsubsection{Description Generation Pipeline}\label{sec:descgen} 
As shown in Figure \ref{fig2}, our description generation pipeline ingests raw threat intelligence from VirusTotal~\cite{virustotal}, canonical family labels from AVClass~\cite{Sebastin2016AVclassAT}, and MITRE ATT\&CK~\cite{mitre_attack} mappings extracted via VirusTotal and FLARE CAPA~\cite{The_FLARE_Team_capa_a_tool_2020}. The pipeline filters noise from these heterogeneous artifacts and routes the cleaned telemetry to a multi-agent large language model (LLM) framework that synthesizes expert-grade forensic descriptions. These verified reports serve as the ground-truth text labels for our vision-language model (VLM) training dataset.

\begin{itemize}
    \item \textbf{Threat Intelligence Sources and behavioral Coverage: } Threat intelligence for each malware sample was collected primarily through VirusTotal, which provides detection verdicts, metadata, and, where available, behavioral analysis from sandbox execution. Malware family labels were obtained via AVClass, while MITRE ATT\&CK behavioral mappings were extracted from VirusTotal's dynamic analysis reports and also used CAPA (FLARE Capability Analysis). CAPA performs static capability detection on PE files, identifying capabilities such as persistence mechanisms, anti-analysis techniques, and network behavior without requiring execution. The outputs from both sources were filtered, merged and formatted into a unified JSON structure, which served as the input to the multi-agent description generation pipeline.
    \item \textbf{Description Generation: } The description generation stage forms the core of the pipeline and is responsible for producing the forensic summaries that constitute the textual labels of the training dataset. To ensure that only eligible and previously unprocessed samples are passed to the LLM agents, we introduce a preliminary validation component, referred to as the \textit{gatekeeper}. It acts as a filtering mechanism that checks the processing status and completeness of each candidate record before LLM inference.\\
    \textbf{Gatekeeper Validation -} Before invoking the LLM agents, the gatekeeper performs two sequential checks on each candidate record. First, it checks the execution logs to determine whether the pipeline has already processed the sample successfully. It skips previously processed samples to avoid duplicate API calls and support pipeline resumption. Second, it verifies data completeness. Each sample must have an AVClass malware family label and corresponding MITRE ATT\&CK behavioral mappings. The pipeline excludes samples that lack either component because they do not provide sufficient information for grounded forensic report generation. The gatekeeper records the exclusion reason for each rejected sample. This validation prevents redundant API calls, reduces token consumption, and reserves LLM inference for complete records.\\
         \textbf{Analysis Agents - }Each malware sample is evaluated independently along two diverse analytical paths, invoked sequentially in the pipeline. Both agents receive the same filtered JSON as input but operate on different underlying language models (agent 1 uses \textbf{qwen3-32b} and agent 2 uses \textbf{llama-4-scout-17b-16e-instruct}), intentionally introducing analytical diversity. 
         To accommodate provider-specific rate limits and context-window constraints, Agent~1 implements an automated chunking mechanism for oversized reports. It divides each report into two parts: a core chunk containing metadata, AVClass labels, and VirusTotal summaries, and a behavioural chunk containing MITRE ATT\&CK mappings. The agent analyses each chunk independently and consolidates the partial outputs into a single report.
         Each agent produces a structured Pydantic-validated forensic report encompassing malware family and superclass classification, overall threat verdict, engine detection ratios, major vendor consensus, identified MITRE ATT\&CK tactics and techniques, key behavioral capabilities, suspicious API imports, and a concluding threat assessment. 
         The two agents independently analyse the input data without access to each other's outputs. Their reports may therefore differ in emphasis, level of detail, and phrasing. The judge agent (\textbf{gemini-3.1-flash-lite}) uses these differences to produce a consolidated forensic report. The verbatim operational persona, data sources, and analytical strategy prompt used to guide both analysis agents are presented in Appendix~\ref{app:prompts}.\\
         \textbf{Judge Agent -} After both analysis agents generate their reports, the judge agent (\textbf{gemini-3.1-flash-lite}) receives the two forensic reports and the original JSON telemetry. It evaluates each report against the source data to identify factual inaccuracies and omissions. It then compares the reports to identify their most accurate and comprehensive findings. Finally, it synthesises a consolidated forensic report, incorporating relevant findings from both agents and correcting identified inaccuracies. This arbitration process serves as the pipeline's primary quality-control mechanism. This arbitration step is the primary quality control mechanism of the pipeline. The exact evaluation criteria, individual assessment directives, and synthesis prompt governing the judge agent are detailed in Appendix~\ref{app:prompts}.

\begin{figure*}[!t]
\centering
\includegraphics[width=\textwidth]{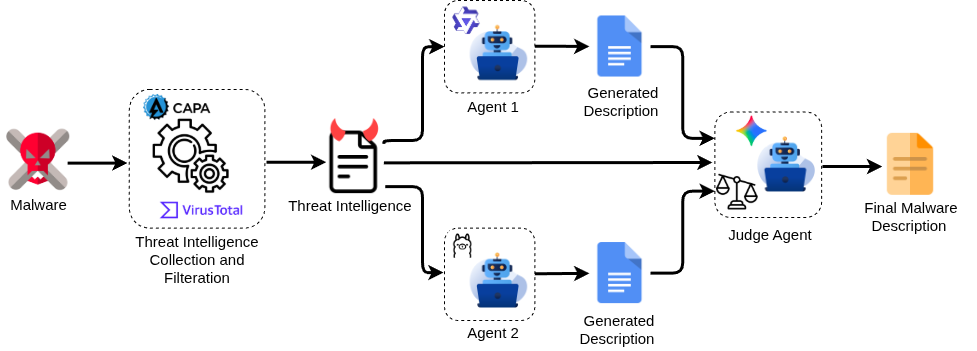}
\caption{Description Generation Pipeline} \label{fig2}
\end{figure*}
    \item \textbf{Quality assessment: }\label{sec:QA}To validate the quality of the descriptions produced by the judge agent, 351 of the 4000 generated descriptions were sampled for manual assessment. The sample size follows Cochran's formula\cite{cochran1977sampling} with a finite-population correction, for a 95\% confidence level ($z=1.96$), a 5\% margin of error $e$, an assumed population proportion $p=0.5$ (the most conservative choice) and a population size $N=4000$:
\begin{equation}
\begin{aligned}
n_0=\frac{z^{2}\,p\,(1-p)}{e^{2}}=\frac{1.96^{2}\times 0.5\times 0.5}{0.05^{2}}\approx 384.2,\\
n=\frac{n_0}{1+\frac{n_0-1}{N}}\approx 350.6\approx 351\quad
\end{aligned}
\end{equation}
The 351 samples were drawn uniformly at random without replacement (fixed random seed). Inter-annotator agreement between the two annotators was assessed using Cohen's kappa~\cite{cohen1960coefficient} for the binary variables \textit{family\_correct} and \textit{superclass\_correct}, and quadratic weighted Cohen's kappa for the ordinal \textit{overall\_score}, which ranges from 1 (unacceptable: family and superclass wrong, or severe errors such as hallucinations or incomplete output) to 5 (excellent: complete coverage of detections, ATT\&CK techniques, capabilities and imports, with a clear technical synthesis); the full scoring guidelines are given in Appendix~\ref{app:rubric}. Cohen's kappa measures agreement while accounting for the agreement expected by chance, and quadratic weighting penalises small differences in ratings less than large ones. We also report the percentage agreement for all three variables. The results are shown in Table~\ref{tab:agreement}.

    \item \textbf{The Final Dataset:} We construct the final dataset by pairing each malware binary's grayscale byte image with its corresponding forensic report generated by the judge agent. The byte image serves as the visual input, while the forensic report provides the textual label. We store each image–report pair as a separate record in a JSONL file. 
\end{itemize}

\begin{table}[!t]
\caption{Inter-annotator agreement of the two experts on 351 judge-arbitrated descriptions}
\label{tab:agreement}
\centering
\begin{tabular}{llccc}
\hline\noalign{\smallskip}
\textbf{Annotation} & \textbf{Metric} & \textbf{N} & \textbf{Agreement (\%)} & \textbf{Kappa} \\
\noalign{\smallskip}\hline\noalign{\smallskip}
\texttt{family\_correct}     & Cohen's $\kappa$                  & 351 & 100.00 & N/A \\
\texttt{superclass\_correct} & Cohen's $\kappa$                  & 351 & 100.00 & N/A \\
\texttt{overall\_score}      & Quadratic-weighted Cohen's $\kappa$ & 351 & 93.73  & 0.899 \\
\noalign{\smallskip}\hline
\end{tabular}
\vspace{1mm}
\begin{minipage}{\columnwidth}
\footnotesize
\textit{Note:} Cohen's $\kappa$ is undefined for the two binary annotations because both annotators assigned the same label to every sample; the observed agreement is perfect (100\%).
\end{minipage}
\end{table}
\subsection{VLM Fine-Tuning}
\subsubsection{Model Selection and Architecture}
The base model selected for fine-tuning is OpenFlamingo 3B (\texttt{OpenFlamingo-3B-vitl-mpt1b})\cite{awadalla2023openflamingoopensourceframeworktraining}, which consists of four components. A CLIP\cite{radford2021learningtransferablevisualmodels} vision encoder (ViT-L/14, OpenAI weights) extracts patch features from the input image and is kept frozen. A Perceiver Resampler which is fully trained, compresses the visual tokens into a fixed number of latent vectors. Gated cross-attention layers, inserted before every layer of the language model, inject the visual latents into the text stream; their projection and feed-forward weights are kept frozen, while the scalar gates that control how strongly visual information enters each layer are trained. The language model backbone (MPT-1B) is adapted with LoRA\cite{hu2021loralowrankadaptationlarge} (rank $r=32$, scaling factor $\alpha=64$, dropout 0.05) applied to its attention projections (\texttt{Wqkv} and \texttt{out\_proj}). In total, 72.5\,M of the 2.69\,B parameters (2.7\%) are trained: 63.0\,M in the Perceiver Resampler, 9.4\,M in the LoRA adapters and 48 gate scalars; the CLIP encoder (427.6\,M), the cross-attention projections (881.0\,M) and the MPT-1B weights (1.31\,B) are frozen. We chose OpenFlamingo-3B because it is open, small enough to be fine-tuned and evaluated repeatedly (three seeds, ablations, perturbations) on shared hardware, and because its separate vision pathway (frozen encoder, trainable resampler and gates) can be adapted to byte images with few trainable parameters. In contrast, larger contemporary VLMs exhibit limited family identification capability without fine-tuning. They predict the same malware family for almost every input image (Section~\ref{sec:familyid}).

Freezing the cross-attention projections is motivated by three considerations. First, the training set contains 2800 image--report pairs, whereas the cross-attention layers hold 0.88\,B parameters; updating them on so little data risks over-fitting and erasing the vision--language alignment learned during pre-training. Second, the visual pathway still adapts to the byte-image domain through the fully trained Perceiver Resampler and the trained gates; Section~\ref{sec:grounding} shows that this adaptation makes the visual features substantially more family-specific. Third, the configuration keeps fine-tuning affordable on shared hardware. Training the cross-attention layers, fully or with low-rank adapters, is left to future work.
\subsubsection{Dataset Format and Input Structure}
We select ten malware families with at least 400 samples each, yielding a dataset of 4,000 samples. We store the dataset in JSONL format and apply a stratified split into training (70\%), validation (10\%), and test (20\%) sets, containing 2,800, 400, and 800 samples, respectively. Each record contains the path to a grayscale byte-array image of the malware binary and its corresponding forensic description generated in Section~\ref{sec:dataset}. During training, the image is converted to three channels and preprocessed by CLIP's image processor (which resizes the $128\times128$ image to the encoder's input resolution) and passed to the model as a vision tensor. The text is formatted with a special image placeholder token, an instruction prompt drawn at random from a pool of six variations, a header line of the form \texttt{Malware Family: <family>}, and the target forensic report followed by an end-of-chunk token. The family in the header is extracted from the reference report by a rule-based parser over the ten family names. Loss is computed only on the tokens that follow the instruction prompt (the family header and the report), not on the prompt itself, using standard cross-entropy with prompt positions and padding masked out. At validation and test time a single fixed prompt is used.

\subsubsection{Training Configuration}\label{sec:trainconf}
 We update only the LoRA adapters, Perceiver Resampler, and cross-attention gates. We train each model for up to ten epochs and apply early stopping based on validation loss, with a patience of four epochs. After each epoch, we generate a forensic report for every validation sample using greedy decoding, with a maximum of 200 new tokens. We select the checkpoint that achieves the highest validation macro-F1 for malware family classification based on the family labels in the generated reports. To measure variability across training runs, we train three models using random seeds 42, 43, and 44. Each model requires approximately seven hours to train on an NVIDIA GeForce RTX 4090. Appendix~\ref{app:training} provides the training details and learning curves.

\section{Evaluation}\label{sec:eval}
All models are evaluated on the held-out test set of 800 samples (80 per family). For the VLM, we report the mean and sample standard deviation over the three training seeds. Where only one model is analysed (calibration, image controls, occlusion, robustness and report baselines), we use the seed-42 model. We compute 95\% confidence intervals using a percentile bootstrap with 1,000 resamples of the test samples. We use the malware family labels in the judge-agent reports as reference labels. These labels derive from AVClass and VirusTotal data. Therefore, our evaluation measures agreement with the pipeline-generated labels rather than an independent ground truth. Since we use a random data split, we also report the main results on test samples without near-duplicates in the training or validation sets (Section~\ref{sec:neardup}).

\subsection{Report Generation and Text Metrics}
We generate reports using greedy decoding (beam width 1, without sampling), a 3-gram repetition constraint, and the first instruction prompt. We assign every sample a fixed generation budget of 646 new tokens. This budget corresponds to the 95th percentile of the training target lengths plus 30 tokens. It prevents the generation process from using reference report lengths at test time. Each generated report begins with the predicted family in the format \texttt{Malware Family: <family>}. We use this header for family classification and remove it before computing text-generation metrics because the reference reports do not contain this field.

BLEU-4 is the sentence-level BLEU (Bilingual Evaluation Understudy)  of NLTK with smoothing method 1 on lower-cased word tokens, averaged over the test set. ROUGE-L F1 uses the \texttt{rouge-score} package with stemming. BERTScore\cite{zhang2020bertscoreevaluatingtextgeneration} F1 uses \texttt{distilbert-base-uncased} with baseline rescaling. Cosine similarity is computed between sentence embeddings (using \texttt{all-MiniLM-L6-v2}) of the reference and generated report; because this model reads at most 256 word pieces, we additionally report a chunked variant that averages the embeddings of 180-word chunks and therefore covers the whole report. The family-keyword metric treats the set of the ten family names that occur in the reference as the target and the set occurring in the generated report as the prediction, and computes precision, recall and F1 per sample. Since most reports state technique identifiers of the MITRE ATT\&CK framework (e.g.\ T1055), we also compute the precision, recall and F1 of the technique IDs in the generated report with respect to those in the reference. This metric counts only exact identifiers, a report that describes a behavior correctly but names a neighbouring or more general technique receives no credit, so it is a lower bound on the behavioral correctness of a report rather than a measure of it; the manual assessment (Section~\ref{sec:manual}) judges the described behavior itself. Finally, we record the share of generated reports that contain an MD5 hash, a hash cannot be inferred from the image, so any hash in a generated report is fabricated.

\subsection{Family Identification and Calibration}
Family identification is evaluated as a ten-way classification task with accuracy and macro-averaged precision, recall and F1. To obtain a probability for each family, and thus to measure calibration and run analyses that would be too expensive with full generation, we additionally score the ten possible first lines. For each test image, we compute the log-likelihood of \texttt{Malware Family: $f$} for every family $f$ given the image and the prompt, and apply a softmax over the ten values. The family ranked first agrees with the family stated in the generated report for 99.9\% of the test samples. Calibration is measured with the expected calibration error (ECE\cite{guo2017calibrationmodernneuralnetworks}, 15 bins), the negative log-likelihood and the Brier score.

\subsection{Baselines}
For family identification, we train image-only classifiers on the same images, splits and labels, a ResNet-18 initialised with ImageNet weights and fine-tuned, a small three-block CNN trained from scratch (both with three seeds and early stopping on validation macro-F1), a logistic-regression probe on the frozen CLIP ViT-L/14 image embedding used by OpenFlamingo, and a 1-nearest-neighbour classifier in the same embedding space. The pre-trained OpenFlamingo model without fine-tuning is evaluated both in free generation and in the forced-choice scoring described above. To test whether a current VLM can be used without domain training, we prompt two instruction-tuned models, Qwen2.5-VL-7B-Instruct~\cite{bai2025qwen25vl} and SmolVLM-Instruct (2.2B)~\cite{marafioti2025smolvlm}, the backbone of ViMaR~\cite{xu2026vimar}, with a description of the byte images and the ten family names, as in the frozen-VLM baselines of~\cite{xu2026vimar}. The images are upscaled to $448 \times 448$ with nearest-neighbour interpolation, which keeps every byte a uniform block. Each model is evaluated in free generation (``answer with the family name only''), in the forced-choice scoring over the ten names and in report generation with the same token budget and decoding as the fine-tuned model.

We construct report-generation baselines using only the training reports. These include: (1) a randomly selected training report; (2) the most representative training report from the true malware family, identified as the medoid in TF-IDF space, which serves as an upper bound for template-based systems; (3) the most representative training report from the family predicted by the VLM, which preserves the VLM's classification accuracy but provides no sample-specific information; and (4) the report of the training sample with the most similar image in CLIP embedding space, representing a retrieval-based approach. We also evaluate two strategies that combine VLM inference with retrieval. In \emph{in-context retrieval}, we prepend the nearest training sample in CLIP embedding space to the query. The retrieved example includes its image, instruction prompt, family header, and forensic report. This allows the VLM to use information from a related malware variant. In \emph{family-constrained retrieval}, we select the report associated with the most similar training sample within the family predicted by the VLM. This strategy combines the VLM's family classification with sample-level information from retrieval.

\subsection{Near-Duplicate Analysis}\label{sec:neardup}
Malware families are distributed as many closely related variants, so a random split can place almost identical samples in the training and the test set, which inflates the results of any learned or retrieval-based system~\cite{arp2022dos}. For every test sample we therefore search the most similar training or validation sample, both on the raw bytes with TLSH and on the rendered image with a perceptual hash (dHash) and the pixel RMSE. A test sample is considered a near-duplicate if its TLSH distance to a training or validation sample is at most 30, or if its image differs from one by at most 4 dHash bits and an RMSE of at most 4 grey levels. 297 of the 800 test samples (37.1\%) are near-duplicates under this definition; the remaining 503 samples form the \emph{clean} subset. All main results are repeated on this subset without retraining (Section~\ref{sec:clean}).

\subsection{Visual Grounding}
To test whether the outputs depend on the image, we replace the input image with a black image, with uniform noise, or with the image of another randomly chosen test sample. The quality of the learned visual features is measured with the silhouette score and the 5-fold cross-validated accuracy of a logistic-regression probe on the mean-pooled CLIP patch features and on the Perceiver Resampler outputs, before and after fine-tuning. For the occlusion analysis, each of 200 randomly chosen test images is divided into 16 horizontal bands, each band is replaced in turn by mid-grey, and the drop in the probability of the correct family is recorded. Because every row of the folded image corresponds to a contiguous byte range, each band is mapped back to the byte range of the file and, with \texttt{pefile}, to the PE regions it covers (headers, sections, overlay); the importance of a region is then compared with its share of the file.

\subsection{Robustness}
We apply perturbations to test binaries in memory, convert the modified bytes into images using the same preprocessing pipeline, and evaluate the models on the resulting images. We do not write or execute the modified binaries. We evaluate four types of perturbations: (1) append random or zero bytes equivalent to 1\%–50\% of the original file size, simulating a PE overlay that the Windows loader ignores; (2) append the minimum number of random bytes required to move the file into the next folding-width bucket in Table~\ref{tab:widths}; (3) randomize the DOS stub between offset \texttt{0x40} and the PE header; and (4) overwrite a random 0.1\%–5\% of the file bytes. Overlay appends and DOS-stub modifications generally preserve the behavior of typical PE files. However, they may affect signed files or programs that read their own overlay. Since we do not execute the modified binaries, we treat these perturbations as plausible attack transformations rather than verified evasion techniques.

\section{Results}\label{sec:results}

\subsection{Family Identification}
\label{sec:familyid}
Table~\ref{tab:classification} compares the fine-tuned VLM with the baselines. Without fine-tuning, OpenFlamingo does not name any of the ten families in its free-form output (0 of 800 reports), and when forced to choose among the ten family names it selects the same family for every input, which yields chance-level accuracy. Current instruction-tuned VLMs behave the same way, prompted with the ten family names, Qwen2.5-VL-7B answers \textit{renos} for all 800 images, both in free generation and in the forced choice, and SmolVLM answers \textit{zeroaccess} for 722 of them in free generation and \textit{renos} for 790 in the forced choice (accuracy 10.0\% and 10.1\%, chance level). This agrees with the frozen-VLM baselines of ViMaR~\cite{xu2026vimar}, without domain training, general VLMs cannot read byte images, regardless of their size. After fine-tuning, the model identifies the family of $91.3 \pm 0.6\%$ of the test samples. Fine-tuning adds three points over a linear probe on the same frozen CLIP encoder (88.3\%), showing that the trained Perceiver Resampler and gates adapt the visual representation to byte images. The image-only CNNs are slightly more accurate (ResNet-18 $93.0 \pm 1.1\%$, small CNN $92.8 \pm 0.4\%$); the difference of about two points is close to the width of the 95\% confidence intervals ($\pm 2$ points on 800 samples). A 1-nearest-neighbour classifier in CLIP space reaches 90.0\%, which shows that a large part of the task can be solved by matching visually similar samples. The VLM is therefore comparable to, but not better than, dedicated image classifiers at family identification; its added value lies in producing the forensic report from the same model.
37\% of the test samples have a near-duplicate in the training data; on the remaining samples all accuracies are three to five points lower, but the ranking of the systems is the same (Section~\ref{sec:clean}).
\begin{table*}[!t]
\caption{Family identification on the test set (800 samples). VLM and CNNs: mean $\pm$ std over three seeds. ECE of the VLM from the likelihood scoring of the seed-42 model; ECE of the CNNs averaged over seeds. Qwen2.5-VL and SmolVLM: prompted with the ten family names, without fine-tuning.}
\label{tab:classification}
\centering
\begin{tabular}{lccc}
\hline
\textbf{System} & \textbf{Accuracy (\%)} & \textbf{Macro F1 (\%)} & \textbf{ECE} \\
\hline
OpenFlamingo, no fine-tuning (generation)   & 0.0   & 0.0  & -- \\
OpenFlamingo, no fine-tuning (forced choice) & 10.0 & 1.8  & 0.899 \\
Qwen2.5-VL-7B, no fine-tuning (forced choice) & 10.0 & 1.8 & 0.182 \\
SmolVLM-2.2B, no fine-tuning (forced choice)  & 10.1 & 2.3 & 0.211 \\
CLIP linear probe                 & 88.3 & 88.3 & 0.067 \\
CLIP 1-nearest neighbour          & 90.0 & 90.0 & 0.100 \\
Small CNN (from scratch)          & $92.8 \pm 0.4$ & $92.8 \pm 0.4$ & 0.024 \\
ResNet-18 (ImageNet init.)        & $93.0 \pm 1.1$ & $93.0 \pm 1.1$ & 0.037 \\
\textbf{Fine-tuned VLM (ours)}    & $\mathbf{91.3 \pm 0.6}$ & $\mathbf{91.3 \pm 0.6}$ & \textbf{0.019} \\
\hline
\end{tabular}
\end{table*}

Table~\ref{tab:perclass} detail the results of the seed-42 model (91.75\% accuracy; macro precision, recall and F1 of 91.83\%, 91.75\% and 91.74\%). Performance is fairly uniform across families, F1 ranges from 0.85 (\textit{winwebsec}) to 0.99 (\textit{vundo}).

\begin{table}[!t]
\caption{Per-family results of the seed-42 model on the test set (80 samples per family)}
\label{tab:perclass}
\centering
\begin{tabular}{lcccc}
\hline\noalign{\smallskip}
\textbf{Family} & \textbf{Precision} & \textbf{Recall} & \textbf{F1} & \textbf{Support} \\
\noalign{\smallskip}\hline\noalign{\smallskip}
zbot          & 0.92 & 0.90 & 0.91 & 80 \\
winwebsec     & 0.83 & 0.88 & 0.85 & 80 \\
renos         & 0.93 & 0.95 & 0.94 & 80 \\
smartfortress & 0.89 & 0.85 & 0.87 & 80 \\
tdss          & 0.88 & 0.86 & 0.87 & 80 \\
zeroaccess    & 0.92 & 0.99 & 0.95 & 80 \\
vundo         & 1.00 & 0.98 & 0.99 & 80 \\
onlinegames   & 0.95 & 0.88 & 0.91 & 80 \\
fakerean      & 0.89 & 0.95 & 0.92 & 80 \\
cycbot        & 0.96 & 0.95 & 0.96 & 80 \\
\noalign{\smallskip}\hline\noalign{\smallskip}
\textbf{Macro average} & 0.92 & 0.92 & 0.92 & 800 \\
\textbf{Accuracy} & \multicolumn{4}{c}{0.918} \\
\noalign{\smallskip}\hline
\end{tabular}

\vspace{2mm}
\footnotesize
\textit{Note:} Averages are over the ten families. The evaluation script also lists an empty ``None/Other'' class, which the model never predicted and which has no test samples; it is excluded here.
\end{table}

The 66 errors of the seed-42 model concentrate on one pair of families, \textit{smartfortress} and \textit{winwebsec} are confused with each other 19 times (11 \textit{smartfortress} samples predicted as \textit{winwebsec} and 8 in the opposite direction), 29\% of all errors. This also explains the lowest precision, 0.83 for \textit{winwebsec}. The second most error-prone family is \textit{tdss}, 10 of its 11 errors are spread over \textit{fakerean} (4), \textit{renos} (3) and \textit{zeroaccess} (3), and 4 \textit{onlinegames} samples are predicted as \textit{tdss}. All other confusions occur at most twice. \textit{Zeroaccess} has the highest recall (0.99), and \textit{vundo} and \textit{cycbot} are identified most reliably (F1 0.99 and 0.96). A detailed confusion matrix is shown in Appendix~\ref{app:perfamily}.

\subsection{Calibration}\label{sec:calibration}
The family probabilities of the VLM are well calibrated (reliability diagram in Appendix~\ref{app:perfamily}), the expected calibration error is 0.019, the negative log-likelihood 0.324 and the Brier score 0.128, and the correct family is among the three most probable ones for 97.5\% of the samples. 582 of the 800 predictions have a confidence above 0.93, and 98.8\% of these are correct. In practice, high-confidence predictions could therefore be accepted automatically and the remaining quarter of the samples routed to an analyst.

\subsection{Visual Grounding}\label{sec:grounding}
Table~\ref{tab:controls} shows that the family decision is driven by the image. With a black image the model predicts the same family for every sample, and with uniform noise accuracy is at chance level. When each sample is paired with the image of another random test sample, the prediction follows the family of the image in 91.6\% of the cases, as often as the model is correct on the real images, and it names the true family of the sample in only 0.7\% of the pairs whose images come from another family.

\begin{table}[!t]
\caption{Family identification with ablated images (seed 42, likelihood scoring)}
\label{tab:controls}
\centering
\begin{tabular}{lcl}
\hline
\textbf{Input image} & \textbf{Acc. (\%)} & \textbf{behavior} \\
\hline
Real image                & 91.6 & -- \\
Black image               & 10.0 & always \textit{zeroaccess} \\
Uniform noise             & 10.4 & mostly \textit{onlinegames} \\
Image of another sample & 9.1 & follows the image's \\ 
                        &     & family (91.6\%) \\  
\hline
\end{tabular}
\end{table}

\begin{figure*}[!t]
\centering
\includegraphics[width=\textwidth]{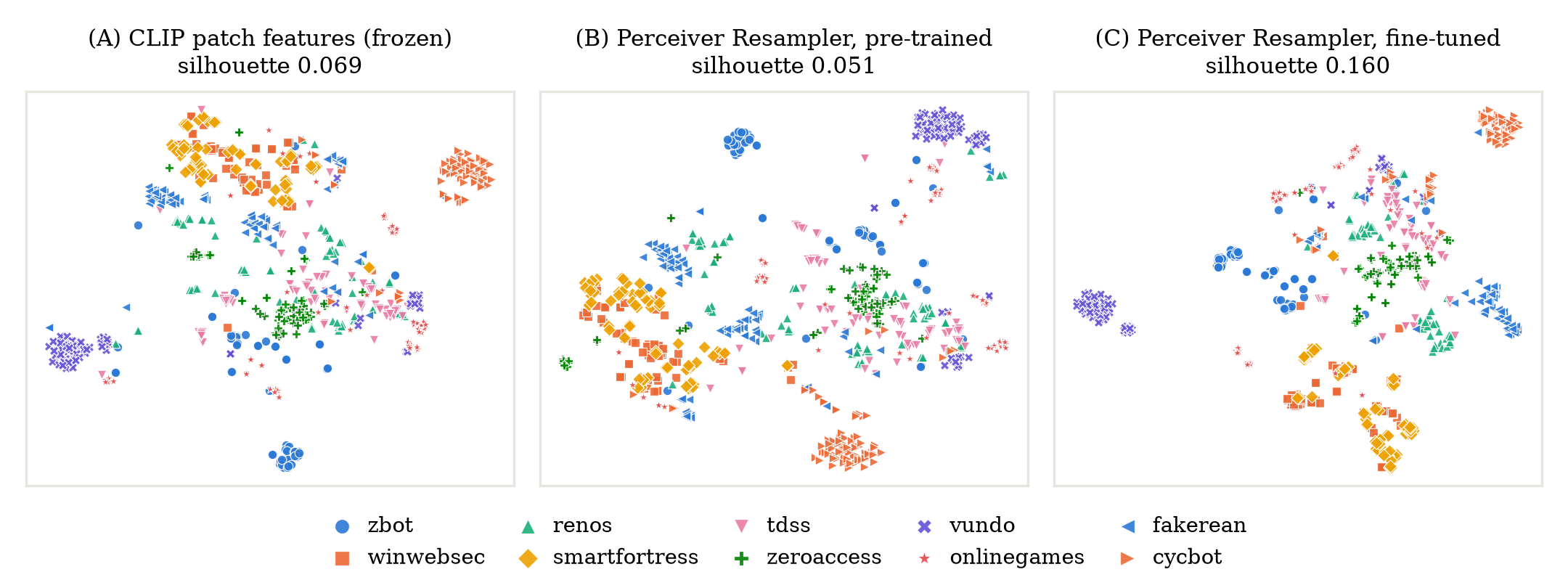}
\caption{t-SNE of the 800 test images in (A) the frozen CLIP patch features, (B) the pre-trained and (C) the fine-tuned Perceiver Resampler outputs (seed 42), coloured by family. The silhouette score of each space is given in the panel title.}
\label{fig:tsne}
\end{figure*}

Fine-tuning also makes the visual features more family-specific which can been seen in  Table~\ref{tab:features}. The frozen CLIP patch features separate the families poorly (linear-probe accuracy 62.6\%, silhouette 0.069), and the pre-trained Perceiver Resampler adds little (68.9\%, 0.051). After fine-tuning, the Perceiver outputs reach a linear-probe accuracy of 86.3\% and a silhouette of 0.160. This quantifies the visual impression of the t-SNE projections in Figure~\ref{fig:tsne}.

\begin{table}[!t]
\caption{Separability of the visual features of the 800 test images (5-fold linear-probe accuracy and silhouette score, cosine distance)}
\label{tab:features}
\centering
\begin{tabular}{lcc}
\hline
\textbf{Features} & \textbf{Probe acc. (\%)} & \textbf{Silhouette} \\
\hline
CLIP patch features (frozen)        & 62.6 & 0.069 \\
Perceiver Resampler, pre-trained    & 68.9 & 0.051 \\
Perceiver Resampler, fine-tuned     & \textbf{86.3} & \textbf{0.160} \\
\hline
\end{tabular}
\end{table}

Figure~\ref{fig:tsne} visualises the three feature spaces of Table~\ref{tab:features} with t-SNE for the 800 test images (cosine distance, perplexity 30). Already in the frozen CLIP space, \textit{cycbot}, \textit{vundo} and part of \textit{zbot} form compact clusters, while \textit{winwebsec} and \textit{smartfortress} share one region and \textit{tdss}, \textit{renos}, \textit{zeroaccess} and \textit{onlinegames} overlap in the centre; the pre-trained Perceiver Resampler shows a similar picture. After fine-tuning, \textit{vundo}, \textit{cycbot} and \textit{fakerean} lie in separate compact clusters at the edge of the map and \textit{zbot} forms its own group, whereas \textit{winwebsec} and \textit{smartfortress} still occupy a common region and \textit{tdss}, \textit{renos}, \textit{zeroaccess} and \textit{onlinegames} remain partly mixed in the centre. These are the families confused most often (Section~\ref{sec:familyid}). Because t-SNE preserves local neighbourhoods rather than the distances between clusters, the improvement is clearer in the silhouette score and the linear probe (Table~\ref{tab:features}) than in the two-dimensional map.

The occlusion analysis (Table~\ref{tab:occlusion}) identifies the binary regions that contribute to the model's predictions. Relative to their proportion of the file size, PE headers have the highest importance (2.2$\times$), followed by the read-only data section \texttt{.rdata} (1.5$\times$), resources section \texttt{.rsrc} (1.5$\times$), and UPX packer sections (1.2$\times$). In contrast, the code section \texttt{.text} contributes less than its relative size (0.8$\times$), while the overlay has negligible influence (0.03$\times$). These results suggest that the model relies primarily on PE build characteristics and embedded data rather than code. For the rogue antivirus families \textit{winwebsec}, \textit{smartfortress}, and \textit{fakerean}, embedded resources such as icons and dialogs may provide discriminative visual features.

\begin{table}[!t]
\caption{Occlusion importance of PE regions relative to their share of the file (200 test samples, seed 42). Values above 1 indicate a region that matters more than its size.}
\label{tab:occlusion}
\centering
\begin{tabular}{lccc}
\hline
\textbf{Region} & \textbf{Importance share} & \textbf{Byte share} & \textbf{Ratio} \\
\hline
PE headers        & 0.087 & 0.039 & 2.23 \\
\texttt{.rdata}   & 0.111 & 0.073 & 1.51 \\
\texttt{.rsrc}    & 0.200 & 0.135 & 1.49 \\
UPX sections      & 0.079 & 0.067 & 1.18 \\
\texttt{.data}    & 0.188 & 0.196 & 0.96 \\
\texttt{.text}    & 0.265 & 0.340 & 0.78 \\
\texttt{.reloc}   & 0.004 & 0.007 & 0.57 \\
Overlay           & 0.001 & 0.030 & 0.03 \\
\hline
\end{tabular}
\end{table}

\subsection{Report Quality}\label{sec:reportquality}	
Table~\ref{tab:textmetrics} reports the quality of the generated reports over the three seeds. The model reaches a BERTScore F1 of $0.597 \pm 0.001$ and a cosine similarity of $0.856 \pm 0.002$ with the reference reports; the lexical scores are lower (BLEU-4 $0.209 \pm 0.004$, ROUGE-L $0.303 \pm 0.002$), as expected for long free-form reports. The family keyword F1 of $0.884 \pm 0.010$ shows that the reports name the family of the sample consistently. The standard deviations across seeds are small, so these results do not depend on a particular training run.

\begin{table}[!t]
\caption{Text metrics of the generated reports on the test set (800 samples): mean $\pm$ std over three training seeds. Cosine: MiniLM embedding of the first 256 word pieces.}
\label{tab:textmetrics}
\centering
\begin{tabular}{lcccc}
\hline
\textbf{Metric} & \textbf{Seed 42} & \textbf{Seed 43} & \textbf{Seed 44} & \textbf{Mean $\pm$ std} \\
\hline
BLEU-4                   & 0.213 & 0.209 & 0.206 & $0.209 \pm 0.004$ \\
ROUGE-L F1               & 0.305 & 0.302 & 0.303 & $0.303 \pm 0.002$ \\
Cosine similarity        & 0.857 & 0.858 & 0.854 & $0.856 \pm 0.002$ \\
BERTScore F1             & 0.596 & 0.598 & 0.597 & $0.597 \pm 0.001$ \\
Family keyword precision & 0.911 & 0.882 & 0.894 & $0.895 \pm 0.014$ \\
Family keyword recall    & 0.894 & 0.891 & 0.881 & $0.888 \pm 0.007$ \\
Family keyword F1        & 0.895 & 0.877 & 0.879 & $0.884 \pm 0.010$ \\
\hline
\end{tabular}
\end{table}

These scores must be read with care, because standard text metrics are largely insensitive to the image. On a balanced subset of 200 test samples (20 per family), we generated reports from a black image and from the image of another random test sample (Table~\ref{tab:blind}). The black image produces the same report for every sample, which never states the correct family, yet its chunked cosine similarity to the references equals that of the reports generated from the real images (0.749 vs.\ 0.750; paired bootstrap $p=0.90$), and it retains 92\% of their BLEU-4 and 94\% of their BERTScore. Reports generated from a mismatched image behave similarly. Only the family and the technique-ID F1 separate them clearly (0.470 for real images vs.\ 0.198 and 0.248). Most of the lexical and embedding similarity therefore stems from the shared report format, whereas the content of the generated reports depends on the image; these metrics should not be used alone to assess forensic reports.

\begin{table}[!t]
\caption{Reports generated from real and ablated images (seed 42, balanced subset of 200 test samples). Cosine: chunked.}
\label{tab:blind}
\centering
\begin{tabular}{lcccccc}
\hline
\textbf{Input image} & \textbf{BLEU-4} & \textbf{ROUGE-L} & \textbf{BERTScore} & \textbf{Cosine} & \textbf{Tech.\ ID F1} & \textbf{Family (\%)} \\
\hline
Real image              & 0.212 & 0.306 & 0.592 & 0.750 & 0.470 & 92.0 \\
Image of another sample & 0.182 & 0.254 & 0.551 & 0.698 & 0.198 & 10.0 \\
Black image             & 0.196 & 0.252 & 0.559 & 0.749 & 0.248 & 10.0 \\
\hline
\end{tabular}
\end{table}
The baselines in Table~\ref{tab:reportbaselines} put the scores into perspective, but they solve an easier task, they do not write a report, they return an existing expert report of another file. The typical report of the predicted family is the same text for every sample of the family, and retrieval returns the report of the most similar training sample, including its hash and the details specific to that file; both require the training reports at inference time. Because they are genuine expert reports, they reproduce the shared report format exactly and score higher on all automatic metrics. The typical report of the family predicted by the VLM, which has the same classification accuracy as the VLM, reaches a BERTScore of 0.656 (VLM 0.596) and a technique-ID F1 of 0.558 (VLM 0.471). Retrieval scores highest (BLEU-4 0.346, technique-ID F1 0.799) because, in a dataset of related variants, the nearest training sample often shares the behavior report of the test sample; this advantage shrinks on samples without near-duplicates (Section~\ref{sec:clean}). The generated reports, in contrast, are new text for the sample at hand. Their sample-specific content is still limited, a report is more similar to its own reference than to the other references of the same family (mean difference 0.008, 95\% CI 0.004--0.011), and it ranks its own reference first among the 80 references of its family in 2.3\% of the cases (chance 1.3\%), compared with 1.5\% for the family template and 5.0\% for retrieval. The reference reports always include the sample's MD5 hash, and the model reproduces this field in 78.4\% of its reports, but none of the generated hashes equals the true hash of the sample, the field is always fabricated. Appendix~\ref{app:example} shows a typical example of a generated report.
\begin{table}[!t]
\caption{Generated reports compared with template and retrieval baselines built from the training reports (seed 42, 800 test samples). Cosine: chunked MiniLM embedding covering the whole report. Tech.\ ID F1: F1 of the exact ATT\&CK technique identifiers. Family: accuracy of the family implied by the report. All systems in the first block return a stored training report of another sample.}
\label{tab:reportbaselines}
\centering
\resizebox{\columnwidth}{!}{%
\begin{tabular}{lcccccc}
\hline
\textbf{System} & \textbf{BLEU-4} & \textbf{ROUGE-L} & \textbf{BERTScore} & \textbf{Cosine} & \textbf{Tech.\ ID F1} & \textbf{Family (\%)} \\
\hline
Random training report                          & 0.249 & 0.280 & 0.586 & 0.734 & 0.239 & 8.5 \\
Typical report of predicted family (VLM)        & 0.313 & 0.380 & 0.656 & 0.796 & 0.558 & 91.8 \\
Typical report of predicted family (ResNet-18)  & 0.313 & 0.380 & 0.656 & 0.795 & 0.554 & 94.0 \\
Typical report of true family (oracle)          & 0.314 & 0.381 & 0.657 & 0.799 & 0.555 & 100.0 \\
Nearest training image (CLIP retrieval)         & \textbf{0.346} & 0.407 & 0.679 & 0.799 & 0.799 & 90.0 \\
Family-constrained retrieval (VLM family)       & 0.345 & 0.406 & 0.678 & 0.799 & 0.803 & 91.8 \\
Family-constrained retrieval (ResNet-18 family) & \textbf{0.346} & \textbf{0.408} & \textbf{0.680} & \textbf{0.800} & \textbf{0.809} & 94.0 \\
\hline
Qwen2.5-VL-7B, no fine-tuning                   & 0.049 & 0.115 & 0.257 & 0.549 & 0.000 & 9.9 \\
SmolVLM-2.2B, no fine-tuning                    & 0.014 & 0.130 & 0.141 & 0.635 & 0.000 & 10.0 \\
\hline
\textbf{Generated report (fine-tuned VLM, ours)} & 0.213 & 0.305 & 0.596 & 0.754 & 0.471 & 91.8 \\
\hline
\end{tabular}
}
\end{table}

Domain fine-tuning is what makes report generation possible. The reports of Qwen2.5-VL-7B and SmolVLM follow the requested first line but almost always name the same family (\textit{zbot} in 789 and 800 of the reports), contain no ATT\&CK technique and no hash, and are further from the references than those of the fine-tuned model (BERTScore 0.257 and 0.141 vs.\ 0.596), and even than a random training report.\\
The two kinds of system have complementary strengths, the VLM identifies the family of the sample, while retrieval returns an expert report of a closely related file. We therefore restrict the nearest-neighbour search to the training samples of the family predicted by the VLM. This changes the retrieved sample for 9.8\% of the test samples and raises the family accuracy of the retrieved reports from 90.0\% to 91.8\% (84.7\% to 87.5\% on the clean subset), at equal text similarity and a slightly higher technique-ID F1 (0.803 vs.\ 0.799). Any accurate classifier serves this purpose, with the predictions of ResNet-18, the combination reaches 94.0\% and 0.809. Such a combination is useful when a database of expert reports is available, but it still returns the report of another file, with that file's hash and details.\\
Generating the report with the VLM from such retrieved evidence would combine both advantages. OpenFlamingo was pre-trained on interleaved image--text sequences, so we placed the nearest training sample and its report before the query as an in-context example. After our fine-tuning, this does not work, the family accuracy falls from 91.8\% to 0\%, and 78 of the 800 reports are empty. A random example, two examples, and an example reduced to the image and the family line fail in the same way (0--5\% accuracy on balanced subsets of 100--200 samples), and the pre-trained model without fine-tuning reaches 1\%. Without an example, the same implementation reproduces plain generation (90\% on 100 samples), so the failure lies in the model rather than in the implementation. Fine-tuning on single image--report pairs therefore removes the in-context ability of the model, and retrieval-augmented generation would have to be learned during fine-tuning.

\subsection{Results on the Leakage-Free Subset}\label{sec:clean}
Table~\ref{tab:clean} repeats the family identification on the near-duplicate and the clean test samples. All systems are almost perfect on the 297 near-duplicates (95.3\% to 99.3\%) and lose between three and five points on the 503 clean samples; the headline accuracies of Table~\ref{tab:classification} are therefore partly inflated by near-duplicates, for the VLM and for the baselines alike. The ranking of the systems does not change, on the clean subset the fine-tuned VLM identifies $86.9 \pm 0.6\%$ of the samples, 2.4 to 3.1 points less than the two CNNs and 2.2 to 2.8 points more than the two CLIP baselines. Macro F1 decreases more than accuracy because the clean subset is no longer balanced, most \textit{zbot} test samples have a near-duplicate in the training data, and only 14 of them remain (between 30 and 80 for the other families), so the per-family results for \textit{zbot} on this subset are uncertain.

\begin{table}[!t]
\caption{Family identification accuracy (\%) on all test samples, on the near-duplicates of training/validation samples and on the remaining clean samples, and macro F1 (\%) on the clean subset. VLM and CNNs: mean $\pm$ std over three seeds.}
\label{tab:clean}
\centering
\begin{tabular}{lcccc}
\hline
\textbf{System} & \textbf{All} & \textbf{Near-dup.} & \textbf{Clean} & \textbf{Clean F1} \\
 & (800) & (297) & (503) & (503) \\
\hline
CLIP linear probe           & 88.3 & 95.3 & 84.1 & 80.2 \\
CLIP 1-nearest neighbour    & 90.0 & 99.0 & 84.7 & 82.2 \\
Small CNN (from scratch)    & $92.8 \pm 0.4$ & $97.5 \pm 0.4$ & $\mathbf{90.0 \pm 0.6}$ & $\mathbf{86.7 \pm 1.1}$ \\
ResNet-18 (ImageNet init.)  & $93.0 \pm 1.1$ & $99.3 \pm 0.6$ & $89.3 \pm 1.5$ & $86.6 \pm 1.5$ \\
Fine-tuned VLM (ours)       & $91.3 \pm 0.6$ & $98.5 \pm 0.5$ & $86.9 \pm 0.6$ & $83.5 \pm 1.5$ \\
\hline
\end{tabular}
\end{table}

The family probabilities remain usable on the clean subset, although they are less well calibrated than on the full test set. The likelihood scoring of the seed-42 model reaches an accuracy of 87.3\% (95\% CI 84.3--90.1\%) on the 503 clean samples, in line with the 87.5\% of its generated reports; the ECE rises from 0.019 to 0.037, the negative log-likelihood from 0.324 to 0.480 and the Brier score from 0.128 to 0.188, and the correct family is among the three most probable ones for 96.0\% of the samples. 335 of the 503 predictions (66.6\%) have a confidence above 0.93, and 97.9\% of these are correct, so the triage rule of Section~V-B still holds, but it routes a larger share of the samples (one third instead of one quarter) to an analyst.

The generated reports are hardly affected by near-duplicates (Table~\ref{tab:cleanreports}), on the clean subset their text similarity changes little (BLEU-4 0.209 vs.\ 0.213, BERTScore 0.589 vs.\ 0.596). Retrieval loses the most, in particular in technique-ID F1 (0.718 vs.\ 0.799), which confirms that part of its advantage on the full test set comes from near-duplicates sharing the behavior report of the test sample; as a stored expert report, it nevertheless still matches the references more closely than generated text. 77.5\% of the generated reports for clean samples contain a fabricated MD5 hash.

\begin{table*}[!t]
\caption{Generated reports compared with the template and retrieval baselines on the 503 clean test samples (seed 42; metrics as in Table~\ref{tab:reportbaselines}).}
\label{tab:cleanreports}
\centering
\resizebox{\columnwidth}{!}{%
\begin{tabular}{lcccccc}
\hline
\textbf{System} & \textbf{BLEU-4} & \textbf{ROUGE-L} & \textbf{BERTScore} & \textbf{Cosine} & \textbf{Tech.\ ID F1} & \textbf{Family (\%)} \\
\hline
Random training report                         & 0.250 & 0.277 & 0.585 & 0.736 & 0.235 & 9.0 \\
Typical report of predicted family (VLM)       & 0.306 & 0.367 & 0.647 & \textbf{0.811} & 0.514 & 87.5 \\
Typical report of predicted family (ResNet-18) & 0.307 & 0.366 & 0.648 & 0.809 & 0.505 & 90.5 \\
Typical report of true family (oracle)         & 0.308 & 0.369 & 0.650 & 0.815 & 0.506 & 100.0 \\
Nearest training image (CLIP retrieval)        & \textbf{0.329} & \textbf{0.387} & \textbf{0.665} & 0.796 & \textbf{0.718} & 84.7 \\
\textbf{Generated report (VLM)}                & 0.209 & 0.296 & 0.589 & 0.753 & 0.439 & 87.5 \\
\hline
\end{tabular}%
}
\end{table*}

\subsection{Manual Assessment of the Generated Descriptions}
\label{sec:manual}
 
To assess the quality of the descriptions generated by the fine-tuned model, 260 of the 800 test-set descriptions were sampled for manual assessment. The sample size follows Cochran's formula with $n_0\approx 384.2$ (as before) and a population size $N=800$:
\begin{equation}
n=\frac{n_0}{1+\frac{n_0-1}{N}}\approx 259.7\approx 260 .
\end{equation}
The 260 samples were drawn uniformly at random without replacement (fixed random seed) from the samples for which both the reference report and the generated description exist. Three annotators independently assessed the same 260 pairs of reference and generated description. As in the earlier assessment of the pipeline labels, they gave a binary score for whether the generated description identifies the correct malware \textit{family} and a binary score for whether it identifies the correct \textit{superclass}. In addition, each generated description received a score on a 1--5 ordinal scale measuring how accurately and completely it captures the MITRE ATT\&CK Tactics, Techniques, and Procedures (TTPs) of the reference description:
\begin{itemize}
    \item \textbf{1 -- None:} None of the reference TTPs are correctly identified (e.g., the generated description omits the MITRE ATT\&CK section or lists only incorrect or unrelated techniques).
    \item \textbf{2 -- Very Few Correct:} Only a minimal fraction of the reference TTPs are accurately identified, with most missing or misclassified.
    \item \textbf{3 -- Few Correct:} Some of the reference TTPs are correctly captured (for example, identifying one of two key techniques), while notable portions remain missing or inaccurate.
    \item \textbf{4 -- Most Correct:} The majority of the reference TTPs are accurately identified, with only minor omissions or slight inaccuracies.
    \item \textbf{5 -- All Correct:} Every TTP present in the reference description is accurately identified.
\end{itemize}
 
Inter-annotator agreement was measured with Fleiss' kappa\cite{Fleiss1971} for the two binary variables. Because Fleiss' kappa does not take the distance between ordinal categories into account, the 1--5 score was instead evaluated with Cohen's kappa with quadratic weights, computed for each of the three annotator pairs and averaged. For every measure a 95\% confidence interval was obtained by a percentile bootstrap over the samples (1000 resamples). Following the conventional bands of Landis and Koch\cite{landis1977measurement}, values above 0.80 are read as almost perfect agreement.
 
Table \ref{tab:fleiss} shows the results. The annotators agreed on the family of every sample (Fleiss' $\kappa=1.000$), and agreement on the superclass was almost perfect ($\kappa=0.958$, 95\% CI 0.927--0.984). For the 1--5 score the mean pairwise weighted kappa is 0.804 (95\% CI 0.760--0.840), with pairwise values of 0.869, 0.782 and 0.761. The point estimate falls in the almost-perfect band, but the lower end of its confidence interval lies in the substantial band, so the ordinal score is the least consistent of the three judgements, as expected for a graded rather than binary decision.
 
\begin{table}[!t]
\caption{Inter-annotator agreement of the three annotators on 260 generated descriptions}
\label{tab:fleiss}
\centering
\begin{tabular}{llccc}
\hline\noalign{\smallskip}
\textbf{Annotation} & \textbf{Statistic} & \textbf{Kappa} & \textbf{95\% CI} & \textbf{Agreement} \\
\noalign{\smallskip}\hline\noalign{\smallskip}
Family identified     & Fleiss' $\kappa$                     & 1.000 & 1.000--1.000 & Almost perfect \\
Superclass identified & Fleiss' $\kappa$                     & 0.958 & 0.927--0.984 & Almost perfect \\
TTP score (1--5)      & Mean pairwise weighted $\kappa^{*}$  & 0.804 & 0.760--0.840 & Almost perfect \\
\noalign{\smallskip}\hline
\end{tabular}
\vspace{1mm}
\begin{minipage}{\columnwidth}
\footnotesize
$^{*}$Cohen's $\kappa$ with quadratic weights, averaged over the three annotator pairs.
\end{minipage}
\end{table}
The assessment itself shows that 88.5\% of the sampled generated descriptions identify the correct family (95\% CI 84.2--92.3\%). The annotators observed that many descriptions explain a behavior of the reference correctly while stating a wrong or more general technique identifier. Such reports receive no credit in the technique-ID F1, which therefore underestimates their behavioral correctness.

\subsection{Robustness}
Table~\ref{tab:robustness} reports the accuracy of the VLM and of two image-only baselines on perturbed test binaries. Edits that leave the image geometry unchanged hardly affect the VLM: randomising the DOS stub changes its accuracy by $-0.1$ points, and overwriting 0.1\% or 1\% of all bytes by $+0.2$ and $-1.0$ points, as for the baselines. Appended data is its weakness. Appending random bytes amounting to only 1\% of the file size, a strip of high-entropy rows at the bottom of the image, reduces its accuracy by 10.8 points (ResNet-18 0.9, CLIP probe 3.6), and appending 10\% by 20.6 points (8.1 and 13.5). Appending zero bytes affects the VLM no more than the baselines ($-8.1$ points for 5\%, $-13.5$ for 25\%), so it is the high-entropy content, not the additional rows, that disturbs the model. Large modifications affect all models: appending 50\% random bytes costs 42.1 (VLM), 48.4 (ResNet-18) and 26.2 points (CLIP probe), and moving a file into the next folding-width bucket, which refolds the whole image, 41--51 points; even for the 94 files that reach it with at most 10\% additional bytes, the VLM loses 11.7 points (95\% CI 5.3--19.1). An attacker can thus considerably reduce the VLM's accuracy with a small random overlay, to which image classifiers are less sensitive; byte-level classifiers are known to be vulnerable to such appended content~\cite{kolosnjaji2018adversarial,suciu2019exploring,demetrio2021functionality}.

\begin{table}[!t]
\caption{Accuracy (\%) on perturbed test binaries and change (points) relative to the clean accuracy of the same model on the same files. VLM: seed 42, likelihood scoring; ResNet-18 retrained for this experiment (seed 42); CLIP probe as in Table~\ref{tab:classification}. Rows with $n<800$ cover only the files to which the perturbation applies.}
\label{tab:robustness}
\centering
\begin{tabular}{lcccc}
\hline
\textbf{Perturbation} & $\mathbf{n}$ & \textbf{VLM} & \textbf{ResNet-18} & \textbf{CLIP probe} \\
\hline
None                                  & 800 & 91.6           & 92.3           & 88.3 \\
Append random bytes, 1\%              & 800 & 80.9 ($-10.8$) & 91.4 ($-0.9$)  & 84.6 ($-3.6$) \\
Append random bytes, 5\%              & 800 & 78.1 ($-13.5$) & 87.3 ($-5.0$)  & 79.1 ($-9.1$) \\
Append random bytes, 10\%             & 800 & 71.0 ($-20.6$) & 84.1 ($-8.1$)  & 74.8 ($-13.5$) \\
Append random bytes, 25\%             & 800 & 59.6 ($-32.0$) & 68.9 ($-23.4$) & 70.6 ($-17.6$) \\
Append random bytes, 50\%             & 800 & 49.5 ($-42.1$) & 43.9 ($-48.4$) & 62.0 ($-26.2$) \\
Append zero bytes, 5\%                & 800 & 83.5 ($-8.1$)  & 86.8 ($-5.5$)  & 75.8 ($-12.5$) \\
Append zero bytes, 25\%               & 800 & 78.1 ($-13.5$) & 76.5 ($-15.8$) & 67.9 ($-20.4$) \\
Next width bucket, $\leq$10\% bytes   & 94  & 85.1 ($-11.7$) & 89.4 ($-5.3$)  & 79.8 ($-14.9$) \\
Next width bucket, any size           & 794 & 43.7 ($-48.5$) & 41.4 ($-51.1$) & 47.9 ($-40.8$) \\
Randomised DOS stub                   & 798 & 91.5 ($-0.1$)  & 92.4 ($0.0$)   & 88.5 ($+0.3$) \\
Random byte overwrite, 0.1\%          & 800 & 91.9 ($+0.2$)  & 92.4 ($+0.1$)  & 87.9 ($-0.4$) \\
Random byte overwrite, 1\%            & 800 & 90.6 ($-1.0$)  & 92.3 ($0.0$)   & 86.8 ($-1.5$) \\
Random byte overwrite, 5\%            & 800 & 86.9 ($-4.7$)  & 91.5 ($-0.8$)  & 82.1 ($-6.1$) \\
\hline
\end{tabular}
\end{table}

\subsection{Answers to the Research Questions}
\textbf{RQ1:} The judge-arbitrated reports were rated highly by two independent experts (Table~\ref{tab:agreement}; 93.73\% exact agreement on the overall score, quadratic-weighted $\kappa = 0.90$), and the two experts agreed on the family and superclass judgement of every one of the 351 assessed reports. A comparison with single-agent reports, which would isolate the contribution of the judge, is left for future work.

\textbf{RQ2:} Yes. Fine-tuning turns a model that cannot name any of the families, like current instruction-tuned VLMs used without fine-tuning, into one that identifies the family of $91.3 \pm 0.6\%$ of held-out samples with well-calibrated confidence and writes a forensic report for each sample in the structure of the expert labels. The image-ablation controls, the feature-space measurements and the occlusion analysis show that these outputs depend on the byte image, in particular on its headers, read-only data and resources, and the manual assessment shows that the described behavior is often correct even where the exact technique identifier is not.

\textbf{RQ3:} At family identification, the VLM is comparable to, but slightly less accurate than, image-only CNNs, which however provide no report. Template and retrieval baselines, which return stored expert reports of other files, match the wording and the exact technique identifiers of the references more closely than generated text, retrieval in particular through near-duplicates in the training data; they need the report database at inference time and carry the identifiers of the file they were written for. The conclusions hold on test samples without near-duplicates. Retrieval can be restricted to the predicted family, but retrieved examples cannot be used in context by the fine-tuned model. Generated reports contain fabricated hashes, standard text metrics barely reflect the image, and appending small amounts of random data reduces the VLM's accuracy more than that of image-only CNNs, although header edits and sparse byte changes leave it unaffected. The VLM's contribution is that a single, well-calibrated model provides both the family and a report written for the sample; verifying its identifiers and grounding its content in evidence are the main steps towards deployment.

\section{Discussion and Limitations}\label{sec:disc}
\textbf{What the VLM adds.} The fine-tuned VLM is the only system in our evaluation that both identifies the family and writes a report for the sample at hand. Image-only CNNs are 1.5--1.8 points more accurate at identification but produce no description, and a nearest-neighbour lookup comes within 1.3 points; template and retrieval baselines produce reports only by copying stored reports of other files. The VLM combines identification and description in one model whose confidence is well calibrated and which needs no report database at inference time. Its decisions are traceable to concrete parts of the binary, and the occlusion analysis indicates that these are mostly headers, read-only data and resources. The most frequent confusion, between \textit{winwebsec} and \textit{smartfortress}, involves two rogue antivirus families; given the weight the model gives to the resource section, similar embedded user-interface resources are a plausible cause. Domain fine-tuning is essential for this, current instruction-tuned VLMs used without it ignore the image and predict the same family for almost every sample.

\textbf{Limits of generated reports.} The generated reports reproduce the structure and the family-level content of the expert reports, and the manual assessment shows that their behavioral descriptions are often correct even when the exact technique identifiers are wrong. Their sample-specific content is, however, limited, and stored reports of the same family or of the most similar training sample match the references more closely. Retrieval benefits from the structure of malware datasets, in which related variants share behavior reports; grounding generation in such evidence is the most promising direction, but after fine-tuning on single image--report pairs the model cannot use retrieved samples as in-context examples, so retrieval-augmented generation would have to be learned during fine-tuning. Generated reports also contain fabricated identifiers, such as MD5 hashes, which an analyst could mistake for facts; a deployed system should remove or verify such fields. Finally, reports generated from a black image obtain lexical and embedding scores close to those of real reports. Evaluations of forensic report generation should therefore combine manual assessment of the described behavior with faithfulness checks and simple template and retrieval baselines, and not rely on lexical and embedding metrics alone.

\textbf{Robustness.} Edits that keep the image geometry, such as a modified DOS stub or sparse byte changes, do not affect the VLM. Appending a small random overlay, which does not change the behavior of most PE files, reduces its accuracy by 11 points, while a ResNet-18 loses less than one; appended data of any kind compresses the original content and refolds it when the file crosses a width bucket, and large appends degrade all models. Byte-image models used in practice therefore need training with such perturbations or input normalisation, e.g.\ removing the overlay before rendering.

\textbf{Limitations.} First, the reference reports and family labels are produced by the pipeline itself (from AVclass and VirusTotal data), so the evaluation measures agreement with these labels, and systematic errors of the threat intelligence are inherited. Second, the split is random and 37\% of the test samples have a near-duplicate in the training data. A temporal split or a split by variant clusters would give a more conservative estimate of performance on unseen malware. Third, the task is closed-set, the model always names one of ten families, and its behavior on benign files and unknown families is not evaluated. Fourth, all binaries are reduced to $128 \times 128$ images, which discards fine-grained structure in large files. Fifth, the expert validation of the pipeline labels gave identical family and superclass judgements for every sample, which makes Cohen's $\kappa$ undefined and means these two checks do not discriminate between good and poor reports. Sixth, the robustness perturbations were not executed, so their behavior preservation is assumed rather than verified. Seventh, the behavioral correctness of the generated reports is judged manually on a sample of 260 reports; an automatic measure of described behavior that does not depend on exact technique identifiers remains to be developed. Finally, we did not compare against single-agent labels, and we did not train the cross-attention layers.

\section{Conclusion}\label{sec:concl}
We presented an agentic pipeline for generating forensic malware reports from threat intelligence and used the resulting dataset of 4,000 image--report pairs to fine-tune OpenFlamingo-3B with LoRA. The resulting model jointly identifies malware families and generates forensic reports directly from grayscale byte images, achieving a family identification accuracy of $91.3 \pm 0.6\%$ on 800 held-out samples. Visual ablation, feature-space analysis, and PE-section-based occlusion experiments provide evidence that its predictions depend on structural features of the input binaries.\\
Our evaluation highlights both the potential and limitations of this approach. Although image-only classifiers achieve slightly higher classification accuracy, they cannot generate forensic reports. Generated reports provide meaningful family-level and behavioural information, but their sample-specific content remains limited, and conventional text-similarity metrics do not reliably measure visual grounding. Furthermore, fabricated identifiers and sensitivity to appended random bytes remain important obstacles to practical deployment.\\
Future work will investigate retrieval-augmented fine-tuning, improved behavioural evaluation metrics, robustness-aware training, open-set malware identification, and adaptation of the cross-attention layers. We will also investigate the contribution of judge-based arbitration by comparing multi-agent annotations against reports generated by individual agents.

\section*{Ethical Considerations}
All samples were obtained from VirusShare and was analysed statically. We did not execute any sample ourselves, and the behavioral information was taken from existing VirusTotal reports. The robustness experiments modify byte streams in memory only and no modified executable was written to disk or run. We do not redistribute binaries.

\section*{Data Availability}
Code and dataset (except executable samples) will be made available on request.

\section*{Acknowledgments}
\textit{Generative AI disclosure.} Generative AI (Claude by Anthropic) was used to assist with manuscript editing and certain aspects of the experimental code development. All outputs were carefully reviewed by the authors to ensure their accuracy, originality, and consistency. The authors independently verified the code and experimental results, cross-checked all reported numerical values against the corresponding experimental outputs, and assume full responsibility for the manuscript's content.

\newpage
\appendix

\section{Algorithm of Binary to Image Conversion Pipeline}
\label{app:bintoimg}
Algorithm~\ref{alg:binary_to_image} details the conversion of a binary into the byte image used as model input (Section~\ref{sec:imagegen}). The file is read as a sequence of unsigned bytes, and each byte becomes one grayscale pixel. The bytes are folded into rows whose width depends on the file size, following Nataraj et al.~\cite{nataraj2011malware}, small files get narrow rows and large files wide ones, so that the resulting matrix has a comparable aspect ratio across file sizes and structures such as headers, sections and padding appear as horizontal bands. The last row is padded with zeros, and the matrix is resized to $128 \times 128$ pixels with Lanczos resampling, the input resolution of the model. Each image is named after the MD5 hash of its sample, which links it to the forensic report of the same sample. Re-running the procedure on the original binaries reproduces all 4000 images of the dataset exactly. \\
\textit{Note: }Images were generated with a Pillow version up to 12.3 (all versions from 9.5 to 12.3 produce identical images); Pillow 13.0 changed the Lanczos implementation and alters 9\% of the images (all files folded at widths 32 and 64 and some of those at 256, 512 and 1024) by up to 34 grey levels in individual pixels.

\begin{algorithm}[!t]
\caption{Binary to Image Conversion Procedure}
\label{alg:binary_to_image}
\begin{algorithmic}[1]
\Require Binary executable file
\Ensure Standardized grayscale image of size $128 \times 128$
\State Read the binary file as a one-dimensional byte stream
\State Represent each byte as an unsigned 8-bit integer in the range $0$--$255$
\State Compute file size in kilobytes
\State Assign structural width dynamically:
\If{file size $< 10$ KB}
    \State width $\gets 32$
\ElsIf{file size $\geq 1000$ KB}
    \State width $\gets 1024$
\Else
    \State Look up the width in Table~\ref{tab:widths}
\EndIf
\State Compute required matrix height
\State Append zero-padding until array length is divisible by width
\State Reshape the padded 1D array into a 2D matrix
\State Render the matrix as an 8-bit grayscale image
\State Apply Lanczos resampling to resize image to $128 \times 128$
\State Save the final image in PNG format using the sample MD5 hash as filename
\end{algorithmic} \end{algorithm}

\section{Prompts of the Description Generation Pipeline}
\label{app:prompts}
Table~\ref{tab:agent_prompts} lists the system prompts of the description pipeline (Section~\ref{sec:descgen}). Both analysis agents receive the same prompt and the same combined input of VirusTotal, AVClass and CAPA data; they differ only in the underlying model, so differences between their reports reflect the models rather than the instructions. The prompt asks them to correlate imports with behavioural findings, to base the verdict on the detection ratio and vendor findings, and to use the exact names of the ATT\&CK tactics and techniques found in the data. The judge agent receives the source data together with both reports. It assesses each report against the source data for factual accuracy, comprehensiveness and clarity, compares them, and writes a single report that keeps the correct and complete parts of both and corrects factual errors. These judge-arbitrated reports are the reference reports used for training and evaluation; an example is shown in Fig.~\ref{fig:example}.
\begin{table}[!t]
\caption{System prompts utilized by the multi-agent description generation pipeline}
\label{tab:agent_prompts}
\centering
\scriptsize
\renewcommand{\arraystretch}{0.95}
\begin{tabularx}{\columnwidth}{>{\raggedright\arraybackslash}p{1.8cm}>{\raggedright\arraybackslash}X}
\hline\noalign{\smallskip}
\textbf{Agent} & \textbf{System Prompt} \\
\noalign{\smallskip}\hline\noalign{\smallskip}
\textbf{Analysis Agents} \newline
(\textit{qwen3-32b}, \newline
\textit{llama-4-scout-17b}) & You are an expert Security Analyst specializing in automated malware triage. Your task is to analyze the provided JSON data and generate a structured, highly technical malware report. \par\vspace{0.2em}
\textbf{Input Data Sources:} \newline
You will be provided with a combined JSON report containing: \newline
1. \textit{VirusTotal}: Static analysis results, engine verdicts, and PE import lists. \newline
2. \textit{AVClass}: Consensus-based malware family and superclass identifications. \newline
3. \textit{MITRE\_behavior (CAPA)}: Detailed behavioral signatures mapped to the MITRE ATT\&CK framework. \par\vspace{0.2em}
\textbf{Analysis Strategy:} \newline
1. \textit{Correlate Indicators}: Look for links between technical indicators (imports) and behavioral findings. (e.g., if you see \texttt{T1129 Shared Modules} in MITRE data, verify if the VirusTotal imports support DLL loading). \newline
2. \textit{Evaluate Risk}: Use the detection ratio and major vendor findings to establish the initial verdict. \newline
3. \textit{Decode Behavior}: Use the \texttt{MITRE\_behavior} section to identify specific tactics (Discovery, Execution, etc.) and capabilities (Persistence, Anti-Analysis). \newline
4. \textit{Categorize}: Use AVClass data to provide a precise threat name (e.g., ``Zbot Banker''). \par\vspace{0.2em}
\textbf{Reporting Guidelines:} \newline
$\bullet$ \textit{Precision}: Use the exact names of tactics and techniques as provided in the JSON. \newline
$\bullet$ \textit{Technical Depth}: Highlight specific API imports from VirusTotal that are particularly suspicious. \newline
$\bullet$ \textit{Conciseness}: Avoid generic filler text. Focus on the actual evidence found in the data. \par\vspace{0.2em}
\textit{Note}: Your output must strictly follow the provided JSON schema. \\
\noalign{\smallskip}\hline\noalign{\smallskip}
\textbf{Judge Agent} \newline
(\textit{gemini-3.1-flash-lite}) & You are an expert malware analysis evaluator and editor. Your task is to analyze two different malware analysis reports generated from the same VirusTotal JSON report, compare their strengths and weaknesses, and synthesize a single, perfect report. \par\vspace{0.2em}
You will receive user input containing three sections: ``Original Data'' (the source VirusTotal JSON), ``Analysis Report 1'', and ``Analysis Report 2''. \par\vspace{0.2em}
\textbf{Evaluation Criteria:} \newline
$\bullet$ \textit{Factual Accuracy}: Does the report faithfully represent the source data without introducing hallucinations, external biases, or factual errors? Pay special attention to threat classifications, detection ratios, IoCs, and behavioral analysis. \newline
$\bullet$ \textit{Comprehensiveness}: Does the report capture all critical points, nuances, and context from the source data without unnecessary verbosity? \newline
$\bullet$ \textit{Clarity \& Structure}: Is the report well-organized, logically sequenced, and easy to read? \par\vspace{0.2em}
\textbf{Evaluation Steps:} \newline
\textit{Step 1. Read Thoroughly}: Carefully review the provided Original Data, Analysis Report 1, and Analysis Report 2. \newline
\textit{Step 2. Individual Assessment}: Evaluate Analysis Report 1 and Analysis Report 2 separately against the three Evaluation Criteria, using the Original Data as your absolute ground truth. \newline
\textit{Step 3. Pairwise Comparison}: Compare Analysis Report 1 and Analysis Report 2 directly. Identify which report handles specific concepts better, noting any conflicting information or missing details in either report. \newline
\textit{Step 4. Synthesize}: Based on your thorough analysis and comparison, generate a final ``Perfect Report.'' This report must combine the most accurate and comprehensive elements of both original reports, correct any factual errors based on the Original Data, and maintain a highly readable, professional structure. \\
\noalign{\smallskip}\hline
\end{tabularx}
\end{table}

\section{Scoring Guidelines for the Expert Validation}\label{app:rubric}
The two experts who validated the judge-arbitrated descriptions (Section~\ref{sec:descgen}) scored each of the 351 sampled descriptions with the following guidelines. Besides the binary judgements of whether the family and the superclass are correct, each description received an overall score from 1 to 5:
\begin{itemize}
    \item \textbf{1 -- Unacceptable / Severe Failure:} Total misclassification (failed to identify both the malware family and superclass) and severe errors (heavy hallucinations, corrupt text, incomplete generation, or unparsed JSON output).
    \item \textbf{2 -- Poor / Deficient (Incorrect Family or Superclass):} Classification error (failed to correctly identify either the malware family or superclass), missing core sections (lacks critical elements such as MITRE ATT\&CK mapping or detection summaries), and technical inaccuracies (minor hallucinations or misinterpretations of imported libraries).
    \item \textbf{3 -- Acceptable / Adequate:} Basic fact accuracy (correctly states the verdict, detection count, and primary malware classification), superficial synthesis (lacks deeper technical context or offers generic conclusion statements), and minimalist structure (omits detailed API/library breakdowns or MBC capabilities).
    \item \textbf{4 -- Good / High Quality:} Accurate and reliable (covers all major analysis sections accurately), minor omissions (slightly less granular breakdown of specific API imports or behavioural techniques compared to a 5), and solid structure (well-organised Markdown with actionable insights).
    \item \textbf{5 -- Excellent / Comprehensive:} Complete coverage (fully details VirusTotal detection ratios, MITRE ATT\&CK tactics and techniques, MBC capabilities, and suspicious API imports), deep synthesis (clear technical analysis linking API calls to malicious behaviours such as unpacking, injection, and stealth), and flawless formatting (professional structure with clean Markdown headers and clear conclusions).
\end{itemize}
The scale is ordinal: each level requires the criteria of the levels below it, and the two lowest levels are determined mainly by classification errors and missing or corrupted content.

\section{Training Details}\label{app:training}
This appendix complements the training setup of Section~\ref{sec:trainconf}. Table~\ref{tab:hparams} lists the complete configuration, which is identical for the three seeds; only the random seed changes the data order, the LoRA initialisation and dropout.\\
Figure~\ref{fig:loss} shows the training curves of the three seeds, which nearly coincide. The validation loss is computed over all tokens of the report, of which the family line is a small part, so it does not track the identification performance; the checkpoints selected by validation F1 (epochs 9, 10 and 8) therefore lie slightly after the loss minimum, and early stopping was not triggered within the ten epochs. Since seed 43 reached its best validation F1 in the last epoch, longer training might improve the results slightly.

\begin{table}[H]
\caption{Training hyperparameters}
\label{tab:hparams}
\centering
\begin{tabular}{ll}
\hline\noalign{\smallskip}
\textbf{Hyperparameter} & \textbf{Value} \\
\noalign{\smallskip}\hline\noalign{\smallskip}
Optimizer & AdamW (weight decay 0.01) \\
Learning rate & $2\times10^{-4}$, cosine decay, 3\% warm-up \\
Batch size & 1 per step, 16 gradient-accumulation steps\\
Epochs & 10 maximum (selected: 9 / 10 / 8) \\
Max sequence length & 1100 tokens \\
Gradient clipping & 1.0 (max norm) \\
Gradient checkpointing & Enabled \\
LoRA & $r=32$, $\alpha=64$, dropout 0.05 \\
Early stopping & Validation loss, patience 4, min.\ $\Delta=10^{-4}$ \\
Random seeds & 42, 43, 44 \\
Trainable parameters & 72.5\,M (2.7\%) \\
\noalign{\smallskip}\hline
\end{tabular}
\end{table}

\noindent
\begin{minipage}[t]{0.48\textwidth}
\vspace{0pt}
\centering

\includegraphics[width=0.83\linewidth]{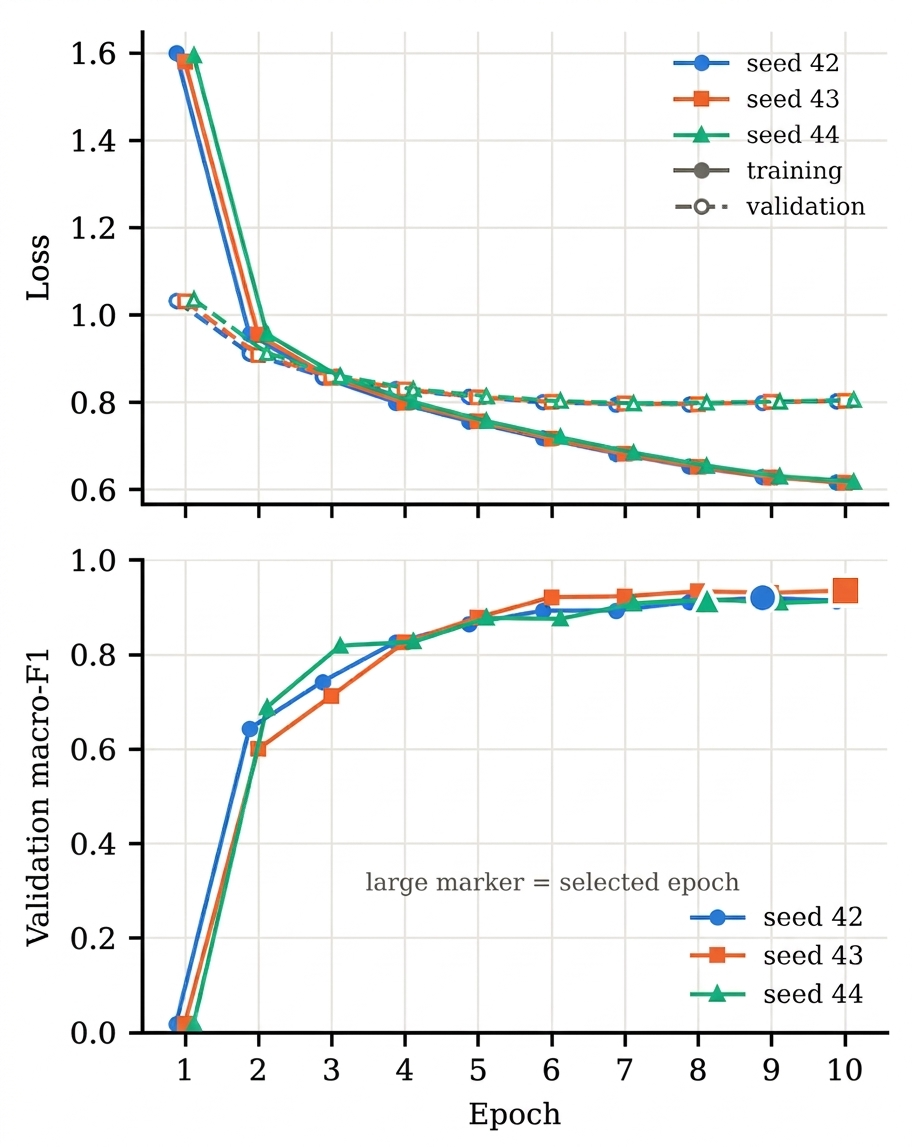}
\captionof{figure}{Training (solid) and validation (dashed) loss and validation macro-F1 across three seeds.}
\label{fig:loss}

\end{minipage}
\hfill
\begin{minipage}[t]{0.48\textwidth}
\vspace{0pt}
\centering
\includegraphics[width=0.99\linewidth]{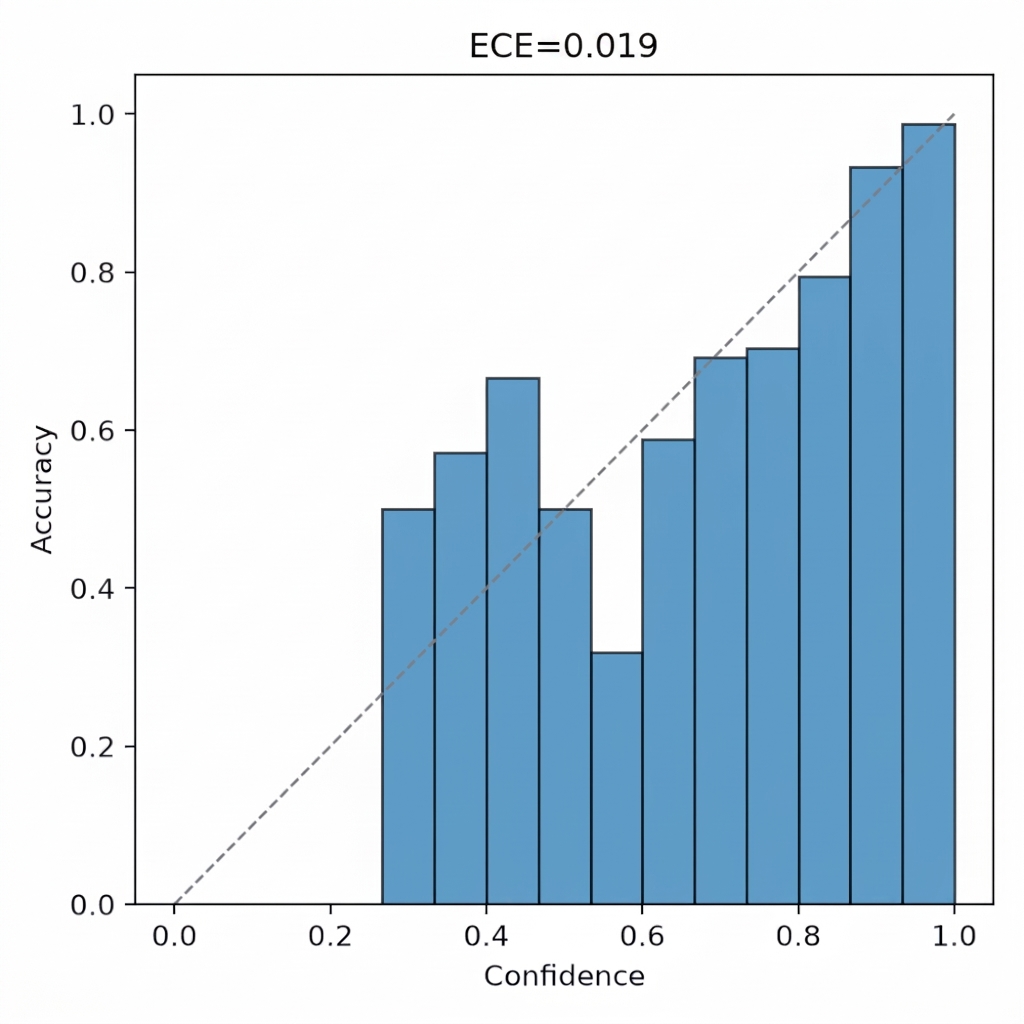}
\captionof{figure}{Reliability diagram of the family probabilities of the fine-tuned VLM (seed 42). ECE = 0.019.}
\label{fig:reliability}

\end{minipage}

\section{Per-Family Errors and Calibration}\label{app:perfamily}
\begin{figure*}[!t]
\centering
\includegraphics[width=\textwidth]{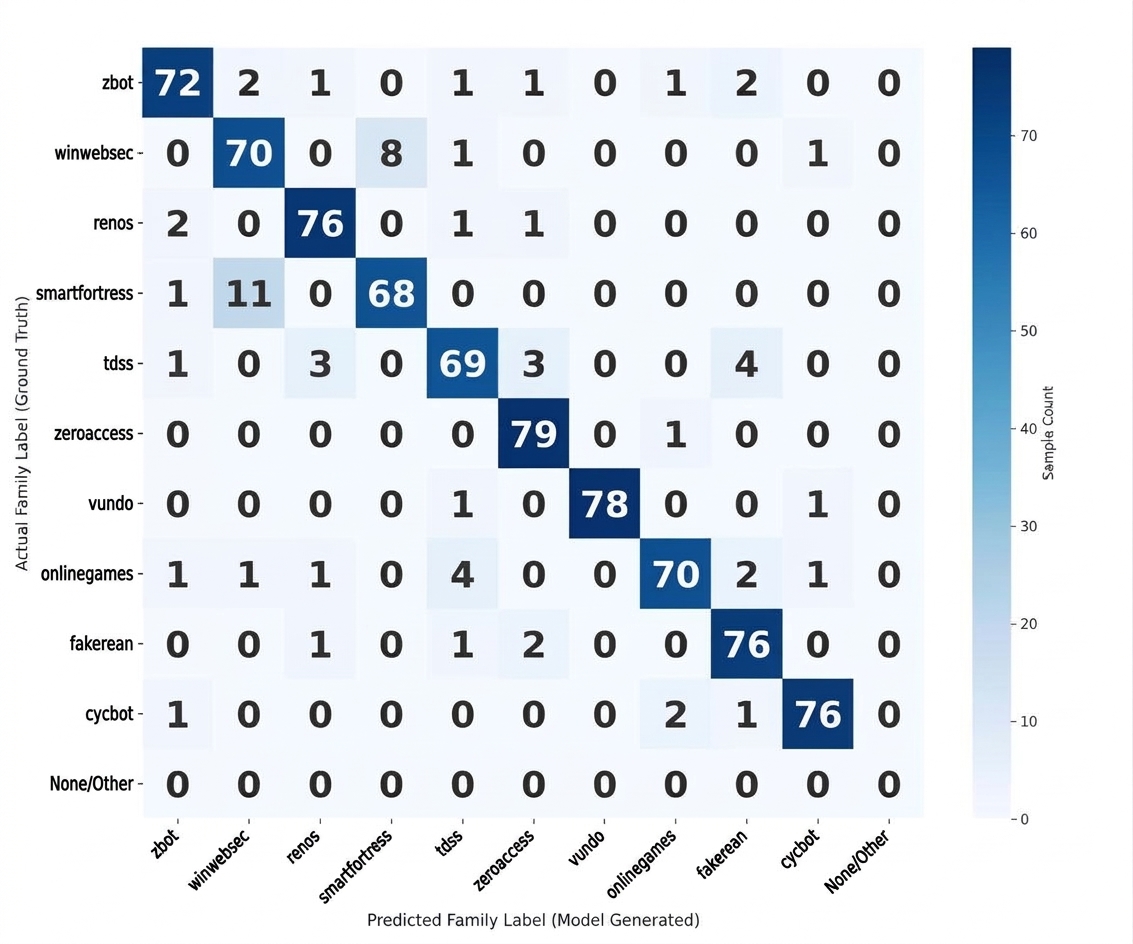}
\caption{Confusion matrix of the seed-42 model on the test set.}
\label{fig:cm}
\end{figure*}

This appendix details the family identification and calibration results of Sections~\ref{sec:familyid} and~\ref{sec:calibration} for the seed-42 model.\\
Fig.~\ref{fig:cm} shows the confusion matrix of the seed-42 model on the test set. The 66 errors concentrate on one pair of families, \textit{smartfortress} and \textit{winwebsec} are confused with each other 19 times (11 \textit{smartfortress} samples predicted as \textit{winwebsec} and 8 in the opposite direction), 29\% of all errors. This also explains the lowest precision, 0.83 for \textit{winwebsec}. The second most error-prone family is \textit{tdss}, 10 of its 11 errors are spread over \textit{fakerean} (4), \textit{renos} (3) and \textit{zeroaccess} (3), and 4 \textit{onlinegames} samples are predicted as \textit{tdss}. All other confusions occur at most twice. \textit{Zeroaccess} has the highest recall (0.99), and \textit{vundo} and \textit{cycbot} are identified most reliably (F1 0.99 and 0.96).

Fig.~\ref{fig:reliability} shows the reliability diagram of the family probabilities. The confidence of the model agrees closely with its accuracy over the whole range, in particular for the high-confidence predictions that make up most of the test set, which supports the triage rule of Section~\ref{sec:calibration}.

\section{Example of a Generated Report}\label{app:example}
\begin{figure*}[t!]
\centering
\footnotesize
\setlength{\tabcolsep}{4pt}
\renewcommand{\arraystretch}{1.0}
\begin{tabularx}{\textwidth}{@{}>{\raggedright\arraybackslash}p{3.0cm}>{\raggedright\arraybackslash\hsize=0.8\hsize}X>{\raggedright\arraybackslash\hsize=1.2\hsize}X@{}}
\hline
\textbf{Input} & \textbf{Report Generated by fine-tuned VLM} & \textbf{Reference report (Generated by judge agent)} \\
\hline
\vspace{1mm}
\includegraphics[width=2.9cm]{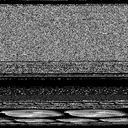}\par\smallskip
Byte image ($128 \times 128$), family \textit{vundo}\par\medskip
\textbf{Prompt:}\par
Analyze this malware binary visualization and provide a detailed forensic report.
&
\vspace{1mm}
\ok{Malware Family: vundo}
\rsec{Malware Analysis Report: \bad{c8c8c9e8d0b4b8d8d9d8f8d7d9c7d7e2}.json}
\rsec{Overview}
Malware Family: \ok{Vundo}\newline
Superclass: \ok{Downloader}\newline
Verdict: \ok{Highly Malicious}\newline
Detection stats: \ok{6/6 engines flagged as malicious}
\rsec{Major Vendor Findings}
McAfee: \bad{Vado-FIRJ}\newline
Kaspersky: \bad{HEUR:Backdoor.Win32.Cidox.gen}\newline
Avast/AVG: \bad{Win32:Cidoz-K [Drp]}\newline
F-Secure: \bad{Trojan.TR/Offend.KD.33698}\newline
Microsoft: \bad{VirTool:Win32/CeeInject.CK}
\rsec{MITRE ATT\&CK Analysis}
\ok{Execution (TA0002): T1059 Command and Scripting Interpreter (supports command line arguments)}\newline
\ok{Stealth (TA0005): Virtualization/Sandbox Evasion (T1497): System Checks (T1497.001)}; \ok{anti-VM strings targeting Xen}
\rsec{Note}
The sample is identified as a \ok{Vundo downloader}. It exhibits characteristics consistent with \ok{dropper behavior}, including \ok{memory allocation for payload execution} and \ok{anti-analysis techniques}.\par\smallskip
\textcolor{gray}{[No sections on behavior capabilities (MBC) and imports.]}
&
\vspace{1mm}
\textbf{Malware Analysis Report: 1a073d6e0e0ea6be0bd03218e1f374fc}
\rsec{Overview}
Original Filename: 1a073d6e0e0ea6be0bd03218e1f374fc.json\newline
Malware Family: Vundo\newline
Superclass: Downloader\newline
Verdict: Highly Malicious
\rsec{Detection Summary}
The sample is flagged as malicious by all 6 listed security engines (AVG, McAfee, Kaspersky, Avast, F-Secure, and Microsoft). Key detections:\newline
AVG/Avast: Win32:Cidox-K [Drp]\newline
McAfee: Vundo.gen.ei\newline
Kaspersky: Trojan-Dropper.Win32.Cidox.ihi\newline
Microsoft: Trojan:Win32/Cidox.GNN!MTB
\rsec{Behavioral Analysis (MITRE ATT\&CK)}
Execution (TA0002): T1059 (Command and Scripting Interpreter): evidence of command line argument handling.\newline
Stealth (TA0005): T1497 (Virtualization/Sandbox Evasion); T1497.001 (System Checks): detection of anti-VM strings targeting Xen.
\rsec{Malware Behavior Capabilities (MBC)}
Create or open registry key; calculate modulo 256 via x86 assembly; write file on Windows.
\rsec{Key Suspicious Imports}
KERNEL32.dll: \texttt{LoadLibraryA}, \texttt{GetProcAddress}, \texttt{VirtualAlloc}, \texttt{VirtualFree}\newline
ADVAPI32.dll: \texttt{RegOpenKeyExA}
\rsec{Conclusion}
The sample is a Vundo-family downloader. Its malicious nature is confirmed by multiple security vendors. It employs anti-analysis techniques (specifically sandbox/virtualization evasion checks) and uses Windows APIs for registry interaction and dynamic memory management, consistent with a dropper/downloader profile. \\
\hline
\end{tabularx}
\caption{Example from the test set. Left: the byte image given to the model and the prompt. Middle: the report generated by the fine-tuned VLM; right: the reference report of the judge agent. Markdown markup is removed from both reports (the markup of the generated report is partly malformed). \ok{Green}: content that agrees with the reference; \bad{red}: fabricated or wrong content. The family, superclass, verdict and the ATT\&CK techniques are reproduced correctly, whereas the file hash is fabricated, the vendor detection names are wrong or garbled, and the capability and import sections are missing.}
\label{fig:example}
\end{figure*}

Fig.~\ref{fig:example} illustrates the findings of Section~\ref{sec:reportquality} on a sample of the \textit{vundo} family from the test set. The model receives only the byte image and the prompt on the left; the reference report on the right was written by the judge agent from the threat-intelligence data of the sample. The generated report follows the structure of the reference and reproduces its family, superclass and verdict, the number of detecting engines, and both ATT\&CK techniques, including the detail that the anti-VM strings target Xen. Other fields are not grounded in the sample, the hash in the title is fabricated, as in every generated report that contains one, and the vendor detection names resemble those of the family but are wrong or garbled (\textit{Cidoz} instead of \textit{Cidox}). The sections on behaviour capabilities and suspicious imports, which depend on sample-specific details, are missing. The example therefore shows both what the model learns from the image, the family and its typical behaviour, and where its reports need verification.

\end{document}